\documentclass[prd,aps,superscriptaddress,floatfix, showkeys,showpacs,nofootinbib,twocolumn,10pt]{revtex4-2}
\pdfoutput=1
\usepackage[utf8]{inputenc}
\usepackage{graphicx,bm,bbm}
\usepackage{slashed,verbatim}
\usepackage{amssymb,graphicx,epstopdf}
\usepackage{slashed,subfigure}
\usepackage{caption}
\usepackage{amsmath,mathtools}
\usepackage{epstopdf,dcolumn}
\usepackage{enumerate}
\allowdisplaybreaks
\usepackage[normalem]{ulem}
\usepackage{cancel}
 \usepackage{graphicx}
\usepackage{subcaption}
\usepackage[colorlinks=true,linktocpage=true,linkcolor=blue,citecolor=blue]{hyperref}
\usepackage{orcidlink} 

\usepackage{titlesec}

\titleclass{\subsubsubsection}{straight}[\subsubsection]

\newcounter{subsubsubsection}[subsubsection]
\renewcommand\thesubsubsubsection{\thesubsubsection.\arabic{subsubsubsection}}

\titleformat{\subsubsubsection}
{\normalfont\normalsize\bfseries}
{\thesubsubsubsection}{1em}{}

\titlespacing*{\subsubsubsection}
{0pt}{3.25ex plus 1ex minus .2ex}{1.5ex}

\makeatletter
\newcommand\l@subsubsubsection{\@dottedtocline{4}{10em}{4em}}
\makeatother

\allowdisplaybreaks
\usepackage[displaymath, mathlines]{lineno}

\def\be {\begin{equation}}
\def\ee {\end{equation}}
\def\bea {\begin{eqnarray}}
\def\eea {\end{eqnarray}}
\def\bc {\begin{center}}
\def\ec {\end{center}}
\def\nn {\nonumber}

\def\({\left(}
\def\){\right)}
\def\[{\left[}
\def\]{\right]}

\newcommand{\imag}{\text{i}}
\newcommand{\spatial}[1]{\boldsymbol{#1}}

\definecolor{red}{rgb}{0.7,0,0}
\definecolor{green}{rgb}{0,0.5,0}

\DeclareGraphicsExtensions{.jpg,.pdf,.eps}
\begin{document}
\title{Electrical conductivity of QGP with nonperturbative partonic dynamics}
\author{Sumit \orcidlink{0000-0001-7137-6433}}
\email{sumit@ph.iitr.ac.in}
\affiliation{School of Physics, Beijing Institute of Technology, Beijing 102488, China}

\author{Yi Lu }
\email{qwertylou@pku.edu.cn}
\affiliation{Department of Physics and State Key Laboratory of Nuclear Physics and Technology, Peking University, Beijing 100871, China}

\author{Fei Gao \orcidlink{0000-0001-5925-5110}} 
\email{fei.gao@bit.edu.cn}
\affiliation{School of Physics, Beijing Institute of Technology, Beijing 102488, China}

\author{Najmul Haque \orcidlink{0000-0001-6448-089X}}
\email{nhaque@niser.ac.in}
\affiliation{School of Physical Sciences, National Institute of Science Education and Research, An OCC of Homi Bhabha National Institute, Jatni 752050, India}

\begin{abstract}
%%%%
We calculate the electrical conductivity of a $(2+1)$-flavor quark--gluon plasma (QGP) at vanishing chemical potentials using a variational formulation of kinetic theory with a $2\leftrightarrow2$ collision kernel. Nonperturbative medium information is incorporated through quark and gluon occupation functions computed within the Dyson--Schwinger equation (DSE) framework. The scattering kernel also employs these nonperturbative propagators together with the nonperturbative effective coupling of QCD, allowing the interaction strength to vary across the relevant kinematic channels. Finite external-quark masses and the full massive scattering kinematics are retained. We find that the temperature-scaled conductivity, $\sigma/T$, rises rapidly at low temperatures, develops a broad plateau over $T\simeq175$--$250~\mathrm{MeV}$, and increases again at higher temperatures. The strange-quark contribution increases with temperature but remains smaller than the combined light-quark contribution throughout the studied range.

\end{abstract}


%\arxivnumber{}
%\allowdisplaybreaks

\maketitle 

\section{Introduction}\label{section_introduction}

Relativistic heavy-ion collisions (HIC) at the Relativistic Heavy Ion Collider (RHIC) and the Large Hadron Collider (LHC) provide a unique laboratory to explore strongly interacting matter at finite temperatures and finite energy densities, where quarks and gluons are the fundamental microscopic degrees of freedom. At vanishing baryon chemical potential, lattice QCD shows a smooth crossover from hadronic matter to the high-temperature QGP regime, with thermodynamic observables that deviate substantially from their ideal-gas limits in this region~\cite{Borsanyi:2010cj}. The successful viscous-hydrodynamic description of collective flow, along with phenomenological extractions of a small value of the shear-viscosity-to-entropy-density ratio, indicates that the matter produced at RHIC and LHC behaves as a strongly interacting fluid rather than as an ideal gas of weakly interacting partons~\cite{Shuryak:2004cy, Gyulassy:2004zy, Heinz:2013th, Busza:2018rrf, Kovtun:2004de}. Transport coefficients connect the microscopic interactions among the medium's constituents with its macroscopic evolution.

The electrical conductivity, $\sigma$, quantifies the response of the electromagnetic (EM) current to a slowly varying electric field. In kinetic theory, its magnitude is determined through the number and momentum distribution of electrically charged quarks and antiquarks, weighted by their velocities, and by the efficiency with which collisions relax the induced electric current. Although gluons do not contribute directly to the EM current, they still affect the charge transport through the quark--gluon scatterings, via the interaction strength of the medium, and their distribution determines the abundance of scattering partners for quarks. Therefore, the conductivity is sensitive not only to the population of charge carriers, but also to the relative roles of the quarks and gluons and to the infrared structure of the scattering kernel~\cite{Cassing:2013iz, Puglisi:2014sha, Puglisi:2014pda}. Electrical conductivity is also relevant to understanding other observables in relativistic HIC. The rapidly moving charged spectators generate intense EM fields during the initial stages of a non-central collision~\cite {Skokov:2009qp, Deng:2012pc}. The induced EM currents in the produced matter can change the subsequent evolution of these fields~\cite{Tuchin:2013apa}, while charge-dependent directed flow in asymmetric collisions is sensitive to the conductivity of the medium~\cite{Hirono:2012rt, Benoit:2025amn}. A further connection arises through the EM current spectral function: the same low-frequency structure that defines $\sigma$ also controls the thermal photon and dilepton emission in the soft limit~\cite{McLerran:1984ay, Aarts:2020dda, Floerchinger:2021xhb}. This relationship has been utilized to constrain an effective QGP conductivity from soft-photon spectra~\cite{Yin:2013kya}. At the same time, low-energy photon and dilepton spectra have been proposed as complementary probes of the conductivity and the electric-current relaxation time~\cite{Floerchinger:2021xhb, Rapp:2024grb, Dwibedi:2025xho}. Anisotropic conductivity in strong magnetic fields has been calculated for hot QED plasma~\cite{Ghosh:2024fkg} and estimated for the QGP~\cite{Ghosh:2024owm}. \\
At asymptotically high temperatures, Arnold, Moore, and Yaffe (AMY) computed transport coefficients at leading-logarithmic and full leading-order accuracy by solving the linearized Boltzmann equation variationally~\cite{Arnold:2000dr,Arnold:2003zc}.
The full leading-order collision kernel includes $2\leftrightarrow2$ scattering with hard-thermal-loop screening of soft exchange and effective collinear $1\leftrightarrow2$ processes with Landau--Pomeranchuk--Migdal resummation~\cite{Arnold:2002zm, Arnold:2003zc}. Diagrammatic studies in scalar field theory and hot QED recover the corresponding linearized kinetic equations through ladder resummation~\cite{Jeon:1994if, Jeon:1995zm, Gagnon:2006hi}. Thus, AMY provides a controlled benchmark at weak coupling, but its quantitative accuracy near the QCD crossover remains uncertain.
%However, in HIC, the relevant temperatures are only a few times the crossover temperature, where a strictly perturbative description of the medium and its infrared screening may be quantitatively unreliable.  

Lattice QCD provides the first-principles constraints on the electrical conductivity in the temperature range relevant to HIC. It calculates the Euclidean vector-current correlator, whereas the conductivity is determined via the low-frequency limit of the corresponding real-time spectral function through the Kubo relation. However, extracting this limit requires an ill-posed analytic continuation. Early quenched lattice-QCD studies found a nonzero conductivity in the deconfined phase and explored its connection with soft EM emission~\cite{Gupta:2003zh, Aarts:2007wj, Ding:2010ga, Francis:2011bt}; subsequent quenched studies improved the continuum extrapolations and the treatment of spectral uncertainties~\cite{Ding:2016hua}, while simulations with dynamical quarks investigated charge transport across and above the crossover~\cite{Amato:2013naa, Aarts:2014nba, Brandt:2015aqk}. Also, Ref.~\cite{Astrakhantsev:2019zkr} studied the magnetic-field dependence of electrical conductivity in $(2+1)$-flavor lattice QCD with physical quark masses, including $B=0$ results at $T=200$ and $250~\mathrm{MeV}$.
%Calculations with $(2+1)$ dynamical flavors at physical quark masses also provide zero magnetic field conductivity estimates at $T=200$ and $250~\mathrm{MeV}$~\cite{Astrakhantsev:2019zkr}. 
%Reconstruction approaches based on spectral ansätze, Bayesian methods, Backus-Gilbert estimators, Tikhonov regularization, and sum-rule constraints broadly support a nonzero conductivity. Still, its magnitude and temperature dependence remain uncertain.
%, particularly near the crossover where the transport contribution is least constrained by the Euclidean data~\cite{Aarts:2020dda}. 

Complementary continuum and transport approaches provide further estimates: the off-shell parton-hadron-string dynamics framework uses dynamical quasiparticle model (DQPM) properties to extract the conductivity from the electric-field response of equilibrated matter~\cite{Cassing:2013iz}, the relativistic Boltzmann equation evaluates the conductivity for prescribed partonic scattering cross-sections using external-field, Green--Kubo, or relaxation-time methods~\cite{Greif:2014oia, Puglisi:2014sha, Puglisi:2014pda}, while quasiparticle models (QPM) constrained by lattice-QCD thermodynamics determine their temperature dependence through effective masses, equilibrium phase-space populations, and microscopic relaxation rates~\cite{Mykhaylova:2020pfk}. The behavior at a finite baryon density has also been explored in quasiparticle and effective chiral models~\cite{Soloveva:2019xph, He:2024amc}, while holographic calculations provide strong-coupling results~\cite{CaronHuot:2006te, Finazzo:2013efa}.
%momentum anisotropy produces distinct longitudinal and transverse conductivities~\cite{Srivastava:2015via, Thakur:2017hfc}, while a magnetic field introduces additional anisotropy between transport parallel and perpendicular to the field~\cite{Hattori:2016lqx, Almirante:2024lqn}. In a magnetic field and at a nonzero quark chemical potential, a Hall conductivity can also arise~\cite{Das:2019ppb}.
%Recently, DQPM extended studies incorporating the gluon-radiation and inverse-absorption process found that the resulting $2\leftrightarrow3$ channels moderately reduce the electrical conductivity relative to its elastic channel contribution in the investigated thermal regime~\cite{Ingrosso:2026dqpm}.
Kinetic theory estimates of electrical conductivity, relevant to HIC, mainly employ the relaxation-time approximation (RTA), which replaces the coupled linearized collision operator with diagonal relaxation terms characterized by effective, generally species- and momentum-dependent relaxation times. Direct Boltzmann and functional variational approaches show that RTA estimates can differ substantially from solutions obtained with the fully linearized collision operator, with the deviations depending on the medium constituents and the differential scattering kernel~\cite{Puglisi:2014sha, Heffernan:2020lsm}. Recently, we have calculated the electrical conductivity of a $(2+1)$-flavor QGP within the RTA quasiparticle framework, incorporating the Gribov-modified gluon propagator in the microscopic scattering rates~\cite{Madni:2024qgp}. Thus, the natural next step is to replace the species-wise relaxation-time reduction by a coupled variational solution of the elastic collision operator, which we have explored here. The Gribov--Zwanziger framework motivates infrared modifications of gluon propagation through a restriction of gauge-field configurations to the first Gribov region and an associated infrared scale~\cite{Gribov:1977wm, Zwanziger:1989mf, Zwanziger:1992qr}. Its finite-temperature applications span bulk observables~\cite{Zwanziger:2004np,Zwanziger:2006sc,Fukushima:2013xsa,Florkowski:2015dmm,Jaiswal:2020qmj,Madni:2024xyj}, electromagnetic observables~\cite{Bandyopadhyay:2015wua}, screening phenomena~\cite{Sumit:2023hjj}, and heavy-quark dynamics~\cite{Wu:2022nbv,Debnath:2023dhs,Madni:2022bea,Sumit:2023oib,Sumit:2025ddb}. \\
In this work, we calculate the electrical conductivity of a $(2+1)$-flavor QGP at vanishing chemical potentials. We follow the variational method of Refs.~\cite{Arnold:2000dr, Arnold:2003zc} and apply it to a collision kernel restricted to the retained $2\leftrightarrow2$ scattering channels. The collision functional includes quark--quark, quark--antiquark, flavor-conversion, and quark--gluon processes. Nonperturbative medium information is incorporated through the light-quark, strange-quark, and gluon occupations computed within the Dyson--Schwinger equation (DSE) framework~\cite{Lu:2023msn, Lu:2023mkn}. The scattering kernel combines the quark and gluon propagator parametrization, based on the infrared behavior of the DSE quark and gluon mass functions, with an infrared-finite effective coupling that depends on temperature and momentum. The vacuum-momentum dependence of this coupling is motivated by the running coupling of QCD obtained from DSEs, that is, the QCD's process-independent effective charge~\cite{Ding:2019qlr, Binosi:2016nme,Cui:2019dwv}, while its temperature dependence is introduced via a gluon dressing factor through the consideration of the Taylor coupling. Temperature-dependent quark masses and exact massive kinematics of the included processes are retained. We determine the total electrical conductivity and its light- and strange-quark contributions. The scaled number densities, $n_i/T^3$, and the mean energy per particle, $\epsilon/n$, provide complementary diagnostics of the supplied occupation functions. \\
%$The resulting $\sigma/T$ develops a broad maximum around $200~\mathrm{MeV}$ and then decreases gradually, while the relative strange contribution increases and becomes comparable to the light contribution near $250~\mathrm{MeV}$. We compare the total conductivity with available lattice-QCD estimates to assess its magnitude and temperature dependence.
The paper is organized as follows. In Sec.~\ref{sec:formalism}, we present the kinetic-theory formulation of the electrical conductivity, the variational solution of the linearized Boltzmann equation in a light-strange trial space, and the massive on-shell phase-space reduction. In Sec.~\ref{sec:matrix_elements}, we present the Born scattering amplitudes and their spin--color normalization with a common coupling and vacuum propagators. Section~\ref{sec:numerical_setup} specifies the DSE-computed occupations, the propagator and effective-coupling prescriptions, and the numerical implementation. Section~\ref{sec:results} presents the thermodynamic diagnostics, the total conductivity, its flavor decomposition, and the comparison with lattice-QCD estimates. Section~\ref{sec:summary} summarizes the findings. 

%We use natural units, $\hbar=c=k_{\rm B}=1$, and set all chemical potentials to zero. The external-particle dispersion parameters and the model inputs used in the numerical results are specified in Sec.~\ref{sec:numerical_setup}.

\section{Kinetic Theory and Variational Framework}\label{sec:formalism}

\subsection{Linearized kinetic equation and electrical response} \label{subsec:linearized_kinetic}

The electrical conductivity is defined through the linear response of the EM current to a weak, static, and spatially homogeneous electric field,
\begin{equation}
\bm j_{\rm EM}=\sigma\bm E.
\label{eq:ohm_law}
\end{equation}
The Kubo relation connects the electrical conductivity to correlations of the electromagnetic current in thermal equilibrium~\cite{Aarts:2020dda}.
%Although the above Eq.~\eqref{eq:ohm_law} defines the electrical conductivity, its microscopic evaluation requires the zero-frequency and zero-momentum limit of the retarded current correlator. 
For a weakly coupled gauge plasma system, a pinching pair of propagators requires the resummation of an infinite set of ladder diagrams, equivalent to a linearized effective kinetic theory with species-dependent distributions and a collision operator encoding the multiple scattering information~\cite{Jeon:1994if, Jeon:1995zm, Gagnon:2006hi, Arnold:2002zm, Arnold:2003zc}. In other words, in the quasiparticle regime, the statistical information contained in the relevant two-point functions is encoded in the species-dependent phase-space distributions $f_a(\bm p,\bm x,t)$. In contrast, the microscopic interactions enter through the collision operator. The response to a weak, homogeneous electric field can therefore be obtained by linearizing the Boltzmann equation around an isotropic thermal equilibrium stationary state. Let $a$ label the quasiparticle species, including flavor and particle--antiparticle identity, while the spin--color degeneracy $\nu_a$ is included explicitly. For an excitation with energy $E_a(p)$, velocity $\bm v_a=\partial E_a/\partial\bm p$, and electric charge $q_a=eQ_a$, the Boltzmann equation reads
\begin{equation}
\left[ \frac{\partial}{\partial t} +\bm v_a\cdot\bm\nabla_{\bm x} +q_a\bm E\cdot\bm\nabla_{\bm p} \right] f_a(\bm p,\bm x,t) = -{C}_a[f].
\label{eq:boltzmann}
\end{equation}
For the direct current (DC) conductivity, the electric field is considered to be static and spatially uniform. We write
\begin{eqnarray}
f_a(\bm p)&=&f_a^{(0)}(p)+\delta f_a(\bm p), \hspace{.15cm}  \nn\\
\mathcal{W}_a(p) &\equiv& f_a^{(0)}(p) \left[1+\xi_a f_a^{(0)}(p)\right],
\label{eq:linearized_distribution}
\end{eqnarray}
where $ \,\,\, \xi_g=+1, \,\,\, \xi_{q,\bar q}=-1$ and
\begin{equation}
f_a^{(0)}(p) = \frac{1}{\exp[\beta E_a(p)]-\xi_a}.
\label{eq:equilibrium_distribution}
\end{equation}
Here, $\beta=1/T$ and the equilibrium distribution satisfies ${\partial f_a^{(0)}}/{\partial[\beta(E_a)]} = -\mathcal W_a.$ For an isotropic dispersion relation, $\bm v_a(\bm p) = \bm\nabla_{\bm p}E_a(p) = v_a(p)\widehat{\bm p}, \, v_a(p)={dE_a}/{dp},$ and hence  
$\bm\nabla_{\bm p}f_a^{(0)}(p) = -\beta v_a(p)\mathcal W_a(p)\widehat{\bm p}.$ For the relativistic massive dispersion relation,
$v_a(p)={p}/{E_a(p)}.$ Since $\delta f_a$ is a rotational scalar and is linear in the electric field, its angular dependence can only occur through $\bm E\cdot\widehat{\bm p}$. We therefore write
\begin{equation}
\delta f_a(\bm p) = \beta^2\mathcal W_a(p)\, \bm E\cdot\bm\chi_a(\bm p), \quad \bm\chi_a(\bm p) = \widehat{\bm p}\,\chi_a(p).
\label{eq:delta_f}
\end{equation}
In the above ansatz, the factor $\beta^2$ allows $\chi_a(p)$ to be chosen dimensionless, while extracting $\mathcal W_a$ simplifies the linearization of the collision term. To see this, consider the statistical part of a process $a(\bm p)+b(\bm k)\leftrightarrow c(\bm p')+d(\bm k')$, 
\begin{align}
\mathcal F[f] ={}& f_a f_b(1+\xi_c f_c)(1+\xi_d f_d) \nonumber\\
&- f_c f_d(1+\xi_a f_a)(1+\xi_b f_b).
\label{eq:gain_loss_factor}
\end{align}
The detailed-balance condition implies $\mathcal F[f^{(0)}]=0$, so the two terms of $\mathcal F$ are equal in equilibrium. We define their common value as the equilibrium statistical factor
\begin{align}
\mathcal P_{ab\leftrightarrow cd}^{(0)} \equiv{}& f_a^{(0)}f_b^{(0)} \left(1+\xi_cf_c^{(0)}\right) \left(1+\xi_df_d^{(0)}\right) \nonumber\\
={}& f_c^{(0)}f_d^{(0)} \left(1+\xi_af_a^{(0)}\right) \left(1+\xi_bf_b^{(0)}\right).
\label{def:P0}
\end{align}
The first-order variation of $\mathcal F$ then becomes
\begin{align}
\delta\mathcal F ={}& \mathcal P_{ab\leftrightarrow cd}^{(0)} \left( \frac{\delta f_a}{\mathcal W_a} +\frac{\delta f_b}{\mathcal W_b} -\frac{\delta f_c}{\mathcal W_c} -\frac{\delta f_d}{\mathcal W_d} \right) \nonumber\\
={}& \beta^2\mathcal P_{ab\leftrightarrow cd}^{(0)} \bm E\cdot \left[ \bm\chi_a(\bm p)+\bm\chi_b(\bm k) -\bm\chi_c(\bm p')-\bm\chi_d(\bm k') \right].
\label{eq:linearized_gain_loss}
\end{align}
Thus, although the full collision functional $C_a[f]$ is nonlinear, its first variation is a linear operator acting on $\bm\chi$. Since $C_a[f^{(0)}]=0$, we define this operator through 
\begin{align}
C_a[f^{(0)}+\delta f] &= \delta C_a+\mathcal O(|\bm E|^2) \notag\\
&\equiv \beta^2\bm E\cdot \bigl(\mathcal C\bm\chi\bigr)_a +\mathcal O(|\bm E|^2).
\label{eq:linearized_collision_definition}
\end{align}
Moreover, $q_a\bm E\cdot\bm\nabla_{\bm p}\delta f_a =\mathcal O(|\bm E|^2)$. Keeping only terms linear in the electric field, Eq.~\eqref{eq:boltzmann} therefore gives
\begin{equation}
-\beta q_a v_a(p)\mathcal W_a(p)\, \bm E\cdot\widehat{\bm p} = -\beta^2\bm E\cdot \bigl(\mathcal C\bm\chi\bigr)_a.
\end{equation}
Equating the coefficients of the arbitrary field $\bm E$ yields
\begin{equation}
\bm S_a(\bm p) = \bigl(\mathcal C\bm\chi\bigr)_a(\bm p), \quad \bm S_a(\bm p) = Tq_a v_a(p)\mathcal W_a(p)\widehat{\bm p}.
\label{eq:linearized_boltzmann}
\end{equation}
Since $q_g=0$, the electric field does not directly generate a gluon source. At vanishing chemical potential, charge-conjugation symmetry gives
\begin{equation}
\bm S_{\bar f}=-\bm S_f, \, \bm S_g=0, \, \chi_{\bar f}(p)=-\chi_f(p), \, \chi_g(p)=0.\!\!
\label{eq:charge_conjugation}
\end{equation}
Nevertheless, gluons contribute to the collision operator through quark--gluon scattering and, therefore, affect the relaxation of the EM current. Thus, the induced electromagnetic current is
\begin{equation}
\bm j_{\rm EM} = \sum_a \nu_a q_a \int_{\bm p} \bm v_a(\bm p)\,\delta f_a(\bm p), \quad \int_{\bm p} \equiv \int\frac{d^3p}{(2\pi)^3}.
\label{eq:electromagnetic_current}
\end{equation}
Substituting Eq.~\eqref{eq:delta_f} and using $\bm v_a=v_a\widehat{\bm p}$ gives
\begin{align}
j_{\rm EM}^{\,i} &= \beta^2\sum_a \nu_a q_a \int_{\bm p} v_a(p)\mathcal W_a(p)\chi_a(p)\, \widehat p^{\,i}\widehat p^{\,j}E^j \nonumber\\ 
&= \frac{\beta^2}{3} \sum_a \nu_a q_a \int_{\bm p} v_a(p)\mathcal W_a(p)\chi_a(p)\,E^i,
\label{eq:current_angular_average}
\end{align}
where rotational invariance,
$\int d\Omega_{\bm p}\,\widehat p^{\,i}\widehat p^{\,j} =(4\pi/3)\delta^{ij}$, has been used. Comparison with Eq.~\eqref{eq:ohm_law} then gives
\begin{equation}
\sigma = \frac{\beta^2}{3} \sum_a \nu_a q_a \int_{\bm p} v_a(p)\mathcal W_a(p)\chi_a(p).
\label{eq:sigma_from_chi}
\end{equation}

\subsection{Variational formulation and collision quadratic form} \label{subsec:variational_collision}
%%%
Writing $q_a=eQ_a$, the source can be expressed as $\bm S=e\bm S^{(Q)}$. Since the QCD collision operator is independent of the EM coupling, the solution $\bm\chi$ scales linearly with $e$, and the conductivity is consequently proportional to $e^2$. However, when collisions couple different flavors, $\bm\chi_a$ need not be proportional to the individual charge $q_a$. At vanishing chemical potential, the quark and antiquark contributions add because $q_{\bar f}\chi_{\bar f}=(-q_f)(-\chi_f)=q_f\chi_f$. With this charge-odd structure established, we recast the linearized Boltzmann equation in a variational form by introducing the inner product
\begin{equation}
(\bm f,\bm g) \equiv \beta^3\sum_a\nu_a \int_{\bm p} \bm f_a(\bm p)\cdot\bm g_a(\bm p),
\label{eq:inner_product}
\end{equation}
where $\nu_q=\nu_{\bar q}=2N_c, \, \nu_g=2(N_c^2-1)$ are the spin--color degeneracies. For an equilibrium background that satisfies the detailed balance condition, together with collision rates obeying microscopic reversibility, the linearized collision operator is self-adjoint and positive semidefinite with respect to the inner product in Eq.~\eqref{eq:inner_product} ~ \cite{Arnold:2003zc, Danhoni:2022xmt}. The linearized Boltzmann equation can be solved variationally by extremizing
\begin{equation}
\mathcal Q[\bm\chi] = (\bm\chi,\bm S) -\frac{1}{2} (\bm\chi,\mathcal C\bm\chi).
\label{eq:variational_functional}
\end{equation}
Let us consider an arbitrary variation $\bm h$ of the response function and write $\bm\chi_\epsilon=\bm\chi+\epsilon\bm h. $ Substitution into the variational functional gives
\begin{align}
\mathcal Q[\bm\chi_\epsilon] &={} (\bm\chi,\bm S) -\frac{1}{2}(\bm\chi,\mathcal C\bm\chi) + \epsilon \left[ (\bm h,\bm S) -\frac{1}{2}(\bm h,\mathcal C\bm\chi) \right. \nn \\
&\left. -\frac{1}{2}(\bm\chi,\mathcal C\bm h) \right] - \frac{\epsilon^2}{2} (\bm h,\mathcal C\bm h).
\end{align}
Since $\mathcal C$ is self-adjoint, $(\bm\chi,\mathcal C\bm h) = (\bm h,\mathcal C\bm\chi),$ and therefore the first variation is
$\delta\mathcal Q = (\bm h,\bm S-\mathcal C\bm\chi).$ Stationarity for an arbitrary $\bm h$ requires $\mathcal C\bm\chi=\bm S.$ The second variation is $\delta^2\mathcal Q = -(\bm h,\mathcal C\bm h) \leq 0,$ because $\mathcal C$ is positive semidefinite. The stationary solution is therefore a maximum along every direction associated with a positive eigenvalue of $\mathcal {C} $. Collision invariants may nevertheless generate zero modes that the collision operator does not relax. Since the electric source is orthogonal to these modes at vanishing chemical potential, adding a zero-mode component to $\bm\chi$ leaves the variational functional unchanged. 

In the vector channel relevant for electrical conductivity, total-momentum conservation generates the common momentum mode $\bm z_a^{(P)}(\bm p) = \beta\bm p, \,\, \mathcal C\bm z^{(P)}=0,$ where the same mode applies to every quasiparticle species. For each $2\leftrightarrow2$ process, its contribution to the collision operator vanishes because
\begin{align}
\bm z_a^{(P)}(\bm p) +\bm z_b^{(P)}(\bm k) -\bm z_c^{(P)}(\bm p') -\bm z_d^{(P)}(\bm k') =\nonumber \\
\beta\left( \bm p+\bm k-\bm p'-\bm k' \right)= 0.
\end{align}
The momentum mode is charge-even, whereas the electric source is charge-odd at vanishing chemical potential. Therefore, their overlap vanishes:
\begin{align}
 (\bm z^{(P)},\bm S) &= \beta^3 \sum_f\nu_f \int_{\bm p} p\,v_f(p)\mathcal W_f(p) \left(q_f+q_{\bar f}\right)\notag\\=0,
\label{eq:source_zero_mode_orthogonality}
\end{align}
where $q_{\bar f}=-q_f$, $\mathcal W_{\bar f}=\mathcal W_f$, and $v_{\bar f}=v_f$ have been used. Hence, the electric source does not excite the conserved momentum mode. We consequently restrict the variational problem to the charge-odd subspace orthogonal to the collision zero modes. Throughout the following, $\mathcal C^{-1}$ denotes the inverse of the collision operator restricted to the charge-odd subspace coupled to the electric source. After projection onto a finite charge-odd basis, it becomes the ordinary inverse of the corresponding collision matrix. The maximizing solution is therefore $\bm\chi=\mathcal C^{-1}\bm S.$ Substituting this solution into $\mathcal Q$ gives its extremal value which is
\begin{align}
\mathcal Q_{\max} &= (\mathcal C^{-1}\bm S,\bm S) -\frac{1}{2} (\mathcal C^{-1}\bm S, \mathcal C\mathcal C^{-1}\bm S)\notag\\&= \frac{1}{2} (\bm S,\mathcal C^{-1}\bm S),
\label{eq:qmax_derivation}
\end{align}
where self-adjointness has again been used. To connect this result with the conductivity, recall that
\begin{equation} 
\bm\chi_a(\bm p) = \widehat{\bm p}\,\chi_a(p), \quad \bm S_a(\bm p) = Tq_a v_a(p)\mathcal W_a(p)\widehat{\bm p}.
\end{equation}
Using Eqs.~\eqref{eq:linearized_boltzmann} and~\eqref{eq:inner_product}, their inner product becomes
\begin{align}
(\bm\chi,\bm S) &= \beta^3\sum_a\nu_a \int_{\bm p} \bm\chi_a(\bm p)\cdot\bm S_a(\bm p) \nonumber\\
&= \beta^2\sum_a\nu_a q_a \int_{\bm p} v_a(p)\mathcal W_a(p)\chi_a(p).
\end{align}
Comparison with Eq.~\eqref{eq:sigma_from_chi} gives $(\bm\chi,\bm S)=3\sigma$. Consequently,
\begin{equation}
\sigma = \frac{1}{3} (\bm S,\mathcal C^{-1}\bm S) = \frac{2}{3}\mathcal Q_{\max}.
\label{eq:conductivity_variational_derivation}
\end{equation}
For an on-shell quasiparticle of species $a$, we define the Lorentz-invariant phase-space measure $d\Pi_a \equiv {d^3p_a}/{(2\pi)^3\,2E_a(p_a)}, \,\, P_a^\mu=\bigl(E_a(p_a),\bm p_a\bigr).$ For a scattering process $a(\bm p_a)+b(\bm p_b)\leftrightarrow c(\bm p_c)+d(\bm p_d)$, we introduce the response difference
\begin{equation}
\Delta\bm\chi_{ab\leftrightarrow cd} \equiv \bm\chi_a(\bm p_a) +\bm\chi_b(\bm p_b) -\bm\chi_c(\bm p_c) -\bm\chi_d(\bm p_d).
\label{eq:collision_response_difference}
\end{equation}
Using the equilibrium statistical factor $\mathcal P_{ab\leftrightarrow cd}^{(0)}$ defined above, the $2\leftrightarrow2$ contribution to the collision quadratic form is
\begin{align}
(\bm\chi,\mathcal C\bm\chi)_{2\leftrightarrow2} &={} \frac{\beta^3}{8} \sum_{abcd} \int d\Pi_a\,d\Pi_b\,d\Pi_c\,d\Pi_d\,
 \nonumber\\
&\times (2\pi)^4 \delta^{(4)} \left(P_a+P_b-P_c-P_d\right) \nonumber\\
&\times \left|\mathcal M_{ab\rightarrow cd}\right|_{\rm sum}^{2} \, \mathcal P_{ab\leftrightarrow cd}^{(0)} \left| \Delta\bm\chi_{ab\leftrightarrow cd} \right|^2 .
\label{eq:collision_quadratic_form}
\end{align}
Here $\sum_{abcd}$ denotes the ordered sum over species, including flavor and particle--antiparticle identity. The matrix element $|\mathcal M_{ab\to cd}|_{\rm sum}^2$ is summed over all external spin and color states, so no additional spin--color degeneracy multiplies the integrand. The factor $1/8$ removes the eightfold counting generated by $a\leftrightarrow b$, $c\leftrightarrow d$, and $(a,b)\leftrightarrow(c,d)$~\cite{Arnold:2000dr, Arnold:2003zc, Danhoni:2022xmt}. 
Since all phase-space and statistical weights are non-negative, Eq.~\eqref{eq:collision_quadratic_form} makes the positive-semidefinite character of the $2\leftrightarrow2$ collision operator manifest, i.e., $(\bm\chi,\mathcal C\bm\chi)_{2\leftrightarrow2}\geq0$. 
Eq.~\eqref{eq:collision_quadratic_form} specifies the $2\leftrightarrow2$ component; the complete leading-order AMY operator also contains effective collinear $1\leftrightarrow2$ processes~\cite{Arnold:2003zc}. 

\subsection{Light--strange trial space and conductivity} \label{subsec:finite_ls_basis}
 %%%
An exact solution of Eq.~\eqref{eq:linearized_boltzmann} would require extremization over the infinite-dimensional space of radial response functions. For a finite-dimensional variational estimate, we introduce linearly independent trial functions $\{\bm\Phi_I\}_{I=1}^{N}$ in the charge-odd vector sector and write
\begin{equation}
\bm\chi(\bm p) =\sum_{I=1}^{N}a_I\bm\Phi_I(\bm p).
\label{eq:finite_basis_expansion}
\end{equation}
The species components have the form $[\bm\Phi_I(\bm p)]_a=\widehat{\bm p}\,\phi_{I,a}(p)$, with $\phi_{I,\bar f}(p)=-\phi_{I,f}(p)$ and $\phi_{I,g}(p)=0$. For the light--strange description adopted here, we use the composite index $I=(A,m)$, where $A\in\{L,S\}$ labels the light and strange response sectors and $m=1,\ldots,N_B$ labels the radial functions. Thus $N=2N_B$, and the species components are
\begin{equation}
\left[\bm\Phi_{Am}(\bm p)\right]_a = \zeta_a^{(A)}\, \widehat{\bm p}\, \phi^{(m)}(p).
\label{eq:species_basis_definition}
\end{equation}
The coefficients $a_{Am}$ have inverse-energy dimensions, so that $\bm\chi$ remains dimensionless. For the species ordering $(u,d,\bar u,\bar d,s,\bar s,g)$, we use
\begin{subequations}
\label{eq:light_strange_species_vectors}
\begin{align}
\bm\zeta^{(L)} &=\frac{1}{\sqrt5}(2,-1,-2,1,0,0,0),\\ 
\bm\zeta^{(S)} &=(0,0,0,0,1,-1,0).
\end{align}
\end{subequations}
These vectors specify the flavor structure of the trial space, with opposite particle--antiparticle responses and no gluon response. The fractional-charge vector decomposes as $\bm Q=Q_L\bm\zeta^{(L)}+Q_S\bm\zeta^{(S)}$, with $Q_L=\sqrt{Q_u^2+Q_d^2}=\sqrt{5}/3$ and $Q_S=Q_s=-1/3$. For the radial dependence, we use the basis family~\cite{Arnold:2000dr, Danhoni:2022xmt}
\begin{equation}
\phi^{(m)}(p) =\frac{p(p/T)^m}{(1+p/T)^{N_B-1}}, \qquad m=1,\ldots,N_B.
\label{eq:radial_basis} 
\end{equation}
The projected source and collision matrix are
\begin{equation}
\widetilde S_I=(\bm\Phi_I,\bm S),\qquad \widetilde C_{IJ}=(\bm\Phi_I,\mathcal C\bm\Phi_J).
\label{eq:projected_source_collision}
\end{equation}
Self-adjointness gives $\widetilde{\bm C}=\widetilde{\bm C}^{\mathrm T}$. The source carries the physical charges $q_a=eQ_a$, so that $\widetilde{\bm S}=e\widetilde{\bm S}^{(Q)}$. The fractional-charge source and collision matrix have the block form 
\begin{equation}
\widetilde{\bm S}^{(Q)} =\begin{pmatrix}\bm S_L^{(Q)}\\ \bm S_S^{(Q)}\end{pmatrix}, \qquad \widetilde{\bm C} =\begin{pmatrix}
\bm C_{LL}&\bm C_{LS}\\ \bm C_{LS}^{\rm T}&\bm C_{SS} \end{pmatrix}.
\label{eq:reduced_source_collision}
\end{equation}
The reported results use $N_B=3$ radial functions in each sector, giving six trial functions and a $6\times6$ collision matrix. Each source block has three components, and each collision block is $3\times3$. Within the trial space, the variational functional becomes
\begin{equation}
\mathcal Q_{N}(\bm a) =\bm a^{\mathrm T}\widetilde{\bm S} -\frac12\bm a^{\mathrm T}\widetilde{\bm C}\bm a.
\label{eq:matrix_variational_functional}
\end{equation}
After excluding collision zero modes as discussed above, stationarity gives
\begin{equation}
\widetilde{\bm C}\bm a=\widetilde{\bm S},\qquad \bm a=\widetilde{\bm C}^{-1}\widetilde{\bm S}.
\label{eq:finite_matrix_solution}
\end{equation}
The matrix solution is exact within the chosen trial space; the finite-space restriction is the variational approximation~\cite{Arnold:2003zc}. The resulting finite-basis conductivity is
\begin{equation}
\begin{aligned}
\frac{\sigma_N}{T} &=\frac{1}{3T} \widetilde{\bm S}^{\mathrm T} \widetilde{\bm C}^{-1}\widetilde{\bm S} =\frac{e^2}{3T} \widetilde{\bm S}^{(Q)\mathrm T} \widetilde{\bm C}^{-1}\widetilde{\bm S}^{(Q)}.
\end{aligned}
\label{eq:final_conductivity_matrix}
\end{equation}
For the electromagnetic normalization and the lattice comparison, we use $e^2=4\pi\alpha_{\rm em},\, \alpha_{\rm em}^{-1}\simeq137.036,\, C_{\rm EM}= {2e^2}/{3}.$ Writing $\bm a^{(Q)}=\widetilde{\bm C}^{-1}\widetilde{\bm S}^{(Q)}$, the sector contributions are obtained from the same variational solution: ${\sigma_A}/{T} ={e^2}/{3T} (\bm S_A^{(Q)})^{\rm T}\bm a_A^{(Q)}, \,\, \sigma=\sigma_L+\sigma_S.$ 

\subsection{Exact momentum-transfer reduction of the \texorpdfstring{$2\leftrightarrow2$}{2-to-2} phase space} \label{subsec:phase_space_reduction}

To reduce the phase space in Eq.~\eqref{eq:collision_quadratic_form}, we introduce the four-momentum transfer $Q^\mu \equiv P_c^\mu-P_a^\mu = P_b^\mu-P_d^\mu = (\omega,\bm q), \,\, q\equiv|\bm q|, \,\, t\equiv Q^2=\omega^2-q^2.$ Consequently, $\bm p_c=\bm p_a+\bm q, \,\, \bm p_d=\bm p_b-\bm q, \,\, E_c=E_a+\omega, \,\, E_d=E_b-\omega.$ The energy-conserving delta function can be decomposed as
\begin{align}
\delta(E_a+E_b-E_c-E_d) &={} \int_{-\infty}^{\infty}d\omega\, \delta(\omega+E_a-E_c) \nonumber\\
&\times\delta(\omega-E_b+E_d).
\label{eq:energy_delta_decomposition}
\end{align}
Choosing $\bm q$ as the polar axis, the two delta functions fix the polar angles of the incoming momenta:
\begin{subequations}
\begin{align}
\delta(\omega+E_a-E_c) ={}& \frac{E_c}{p_aq}\, \delta\!\left(\cos\theta_{aq}-z_a\right) \Theta(E_a+\omega-m_c), \label{eq:delta_angle_a} \\
\delta(\omega-E_b+E_d) ={}& \frac{E_d}{p_bq}\, \delta\!\left(\cos\theta_{bq}-z_b\right) \Theta(E_b-\omega-m_d),
\label{eq:delta_angle_b}
\end{align}
\end{subequations}
where $z_a$ and $z_b$ denote the kinematically selected values of $x_a=\cos\theta_{aq}$ and $x_b=\cos\theta_{bq}$, respectively:
\begin{subequations}
\begin{align}
z_a \equiv\cos\theta_{aq} &= \frac{2\omega E_a+t+m_a^2-m_c^2} {2p_aq}, \label{eq:z_a} \\
z_b \equiv\cos\theta_{bq} &= \frac{2\omega E_b-t-m_b^2+m_d^2}{2p_bq}.
\label{eq:z_b}
\end{align}
\end{subequations}
For the spacelike-transfer sector considered here, the physical phase space satisfies $|z_a|\leq1, \,\, |z_b|\leq1, \,\, -q<\omega<q,$ where the final condition is equivalent to $t<0$. For completeness, the angular constraints can be expressed as analytic lower bounds on the incoming energies. Defining $A\equiv q^2-\omega^2=-t>0, \,\, \Delta_a\equiv t+m_a^2-m_c^2, \,\, \Delta_b\equiv -t-m_b^2+m_d^2,$ the conditions $|z_a|\leq1$ and $|z_b|\leq1$ become
\begin{subequations}
\begin{align}
4AE_a^2-4\omega\Delta_aE_a -\left(\Delta_a^2+4q^2m_a^2\right) &\geq0, \label{eq:Ea_quadratic_constraint} \\
4AE_b^2-4\omega\Delta_bE_b -\left(\Delta_b^2+4q^2m_b^2\right) &\geq0. \label{eq:Eb_quadratic_constraint}
\end{align}
\end{subequations}
The corresponding positive roots are
\begin{subequations}
\begin{align}
E_{a,\min}^{\rm ang} &= \frac{ \omega\Delta_a +q\sqrt{\Delta_a^2+4m_a^2A} }{2A}, \label{eq:Ea_general_bound} \\
E_{b,\min}^{\rm ang} &= \frac{ \omega\Delta_b +q\sqrt{\Delta_b^2+4m_b^2A} }{2A}. \label{eq:Eb_general_bound}
\end{align}
\end{subequations}
Combining the incoming on-shell thresholds, the positive-energy on-shell conditions for the outgoing particles, and the angular-root constraints gives
\begin{subequations}
\begin{align}
E_{a,\mathrm{low}} &= \max\!\left\{ m_a,\, m_c-\omega,\, E_{a,\min}^{\mathrm{ang}} \right\},
\label{eq:Ea_complete_bound} \\
E_{b,\mathrm{low}} &= \max\!\left\{ m_b,\, m_d+\omega,\, E_{b,\min}^{\mathrm{ang}} \right\}.
\label{eq:Eb_complete_bound}
\end{align}
\end{subequations}
Here $\max\{x_1,x_2,x_3\}$ denotes the largest of its three arguments. For the $a$ line, the three entries enforce, respectively, the incoming on-shell threshold $E_a\geq m_a$, the outgoing on-shell condition $E_c=E_a+\omega\geq m_c$, and the existence of a physical angular root, $|z_a|\leq1$. Since all three conditions must hold simultaneously, the physical lower limit is the most restrictive, i.e., the largest, of the three bounds. Likewise, the terms in $E_{b,\mathrm{low}}$ enforce $E_b\geq m_b$, $E_d=E_b-\omega\geq m_d$, and $|z_b|\leq1$.

The equivalent momentum thresholds are $p_{a,\min}^{\rm kin}=\sqrt{E_{a,\rm low}^2-m_a^2}$ and $p_{b,\min}^{\rm kin}=\sqrt{E_{b,\rm low}^2-m_b^2}$. These constraints may be imposed through radial lower limits or through step functions. The momentum-space representation below uses step functions. For mass-preserving scattering, $m_a=m_c$ and $m_b=m_d$, the spacelike energy bounds reduce to
\begin{subequations}
\begin{align}
E_{a,\rm low}^{\rm el} &= \frac{1}{2} \left[ q\sqrt{1+\frac{4m_a^2}{q^2-\omega^2}} -\omega \right], \label{eq:Ea_elastic_bound} \\
E_{b,\rm low}^{\rm el} &= \frac{1}{2} \left[ q\sqrt{1+\frac{4m_b^2}{q^2-\omega^2}} +\omega \right], \label{eq:Eb_elastic_bound}
\end{align}
\end{subequations}
in agreement with Ref.~\cite{Heffernan:2020lsm}. Their massless limit provides the check $p_a=E_a\geq\frac{q-\omega}{2}, \,\,p_b=E_b\geq\frac{q+\omega}{2}.$

After the polar-angle integrations, the outgoing momentum magnitudes are $p_c = \sqrt{(E_a+\omega)^2-m_c^2}, \,\, p_d = \sqrt{(E_b-\omega)^2-m_d^2}.$ The corresponding outgoing polar angles relative to $\bm q$ are
\begin{subequations}
\begin{align}
z_c &\equiv\cos\theta_{cq} = \frac{p_az_a+q}{p_c} \notag\\&= \frac{2\omega E_c-t+m_a^2-m_c^2}{2p_cq}, \label{eq:z_c} \\
z_d &\equiv\cos\theta_{dq} = \frac{p_bz_b-q}{p_d} \notag\\&= \frac{2\omega E_d+t-m_b^2+m_d^2} {2p_dq}. \label{eq:z_d}
\end{align}
\end{subequations}
In particular, the positive sign of the $2\omega E_d$ term in Eq.~\eqref{eq:z_d} follows directly from $\bm p_d=\bm p_b-\bm q$ and $E_d=E_b-\omega$. Since the electrical-conductivity response belongs to the $\ell=1$ vector channel, $\widehat{\bm p}_r\cdot\widehat{\bm p}_s = P_1(\cos\theta_{rs}) = \cos\theta_{rs}.$ The angles between the momenta on the same scattering line are
\begin{subequations}
\begin{align}
\cos\theta_{ac} &= \frac{2E_aE_c+t-m_a^2-m_c^2} {2p_ap_c}, \label{eq:cos_ac} \\
\cos\theta_{bd} &= \frac{2E_bE_d+t-m_b^2-m_d^2} {2p_bp_d}. \label{eq:cos_bd}
\end{align}
\end{subequations}
Choosing the azimuth of $\bm p_a$ as the reference and denoting the relative azimuth of $\bm p_b$ by $\phi$, the remaining cross-line angles are
\begin{equation}
\cos\theta_{rs} = z_rz_s + \sqrt{1-z_r^2}\sqrt{1-z_s^2}\cos\phi, 
\label{eq:cross_line_angles}
\end{equation}
where $(r,s)\in \{(a,b),(a,d),(c,b),(c,d)\}.$ The response factor appearing in the collision quadratic form is therefore
\begin{align}
\hspace{-.0cm}\mathcal R_{ab;cd} &\equiv{}\left| \Delta\bm\chi_{ab\leftrightarrow cd} \right|^2\notag\\& ={} \chi_a^2+\chi_b^2+\chi_c^2+\chi_d^2 +2\chi_a\chi_b\cos\theta_{ab} \nonumber\\
&-2\chi_a\chi_c\cos\theta_{ac} -2\chi_a\chi_d\cos\theta_{ad} -2\chi_b\chi_c\cos\theta_{bc} \nonumber\\ 
&-2\chi_b\chi_d\cos\theta_{bd} +2\chi_c\chi_d\cos\theta_{cd},
\label{eq:expanded_vector_response}
\end{align}
where $\chi_r\equiv\chi_r(p_r)$. The two angular delta functions supply the Jacobian factors $E_c/(p_aq)$ and $E_d/(p_bq)$. Combining these with the radial phase-space measures gives $p_a^2p_b^2q^2\, ({E_cE_d}/{p_ap_bq^2E_aE_bE_cE_d}) = {(p_ap_b)}/{(E_aE_b)}.$ Thus, retaining $p_a$ and $p_b$ as the radial integration variables, Eq.~\eqref{eq:collision_quadratic_form} becomes
\begin{align}
\hspace{-.2cm}(\bm\chi,\mathcal C\bm\chi)_{2\leftrightarrow2} ={}& \frac{\beta^3}{(4\pi)^6} \sum_{abcd} \int_0^\infty dq \int_{-q}^{q}d\omega \int_0^\infty dp_a \int_0^\infty dp_b \nn \\
\times& \int_0^{2\pi}d\phi\, \frac{p_ap_b}{E_aE_b} \left|\mathcal M_{ab\rightarrow cd}\right|_{\rm sum}^{2} \, \mathcal P_{ab\leftrightarrow cd}^{(0)} \, \mathcal R_{ab;cd} \, \nn \\
\times&\Theta_{\rm kin}.
\label{eq:reduced_collision_integral_momentum}
\end{align}
Here, the physical angular and positive-energy constraints are collected in
\begin{equation}
\Theta_{\rm kin} = \Theta(1-z_a^2) \Theta(1-z_b^2) \Theta(E_a+\omega-m_c) \Theta(E_b-\omega-m_d).
\label{eq:kinematic_theta_factor}
\end{equation}
Equation~\eqref{eq:reduced_collision_integral_momentum} is consistent with the momentum-space phase-space reduction of Ref.~\cite{Heffernan:2020lsm}, with the statistical factor and squared matrix element normalized according to the conventions defined above. No small-$q$ or small-angle approximation has been made.
%%%%%%%%%%%%%%%%%%%%%%%%%%%%%%%%%%%%%%%%%%%%%%%%%%%%%%%%%%%%%%%%%%%%%%%%%%%%%%%%%%%%%%%%%%%%%%%%%%%%%%%%%%%%%%%%%%%%%%%%%%%%%%%%%%%%%%%%%
%%%%%%%%%%%%%%%%%%%%%%%%%%%%%%%%%%%%%%%%%%%%%%%%%%%%%%%%%%%%%%%%%%%%%%%%%%%%%%%%%%%%%%%%%%%%%%%%%%%%%%%%%%%%%%%%%%%%%%%%%%%%%%%%%%%%%%%%%
\section{Elastic Scattering Kernel} \label{sec:matrix_elements}
%%%%
The squared matrix elements entering Eq.~\eqref{eq:reduced_collision_integral_momentum} are obtained below at Born order, retaining finite external-quark masses and the full on-shell scattering kinematics. We specify the amplitudes for the four-fermion and quark--gluon channels and state their spin--color normalization. Vacuum propagators and a common strong coupling are used throughout this section. The nonperturbative modifications entering the numerical collision kernel are specified in Sec.~\ref{sec:numerical_setup}.

%The phase space integral mentioned in Eq.~\eqref{eq:reduced_collision_integral_momentum} becomes a definite collision kernel once the squared matrix element is specified for every ordered species process. In this section, we derive the tree-level amplitudes retained in the present calculation, state their spin--color normalization, and explain how they enter the light--strange collision matrix introduced in Sec.~\ref{sec:formalism}. 

Let us consider a generic process $a(P)+b(K)\longrightarrow c(P')+d(K')$. We use the metric $g^{\mu\nu}=\operatorname{diag}(1,-1,-1,-1)$ and the Mandelstam variables $s=(P+K)^2, \,\, t=(P-P')^2, \,\, u=(P-K')^2$, which satisfy $s+t+u=m_a^2+m_b^2+m_c^2+m_d^2$. We write $m_i$ for the mass of quark flavor $i$ and take the up- and down-quark masses to be equal; external gluons are massless. The fixed-species scattering processes retained here are
\begin{align}
q_iq_j&\leftrightarrow q_iq_j, & q_i\bar q_j&\leftrightarrow q_i\bar q_j, \nonumber\\
q_i\bar q_i&\leftrightarrow q_j\bar q_j\quad(i\ne j), & q_i g&\leftrightarrow q_i g, \quad \bar q_i g\leftrightarrow\bar q_i g,
\label{eq:retained_scattering_processes}
\end{align}
where $i,j\in\{u,d,s\}$, with charge-conjugate processes implicitly considered. The incoming and outgoing fermion masses may differ in the flavor-conversion channel ($q_i\bar q_i\leftrightarrow q_j\bar q_j$) when $m_i\ne m_j$. 
%We route momenta along $P\to P'$, so that $P'\leftrightarrow K'$ implies $t\leftrightarrow u$. 
Interchanging the outgoing-leg labels $P'$ and $K'$ interchanges $t$ and $u$. This is only a relabeling for distinguishable final particles, whereas identical-quark amplitudes must be antisymmetrized.
%The retained collision kernel omits $q\bar q\leftrightarrow gg$, $gg\leftrightarrow gg$, and effective collinear $1\leftrightarrow2$ processes and therefore does not constitute the complete leading-order AMY operator.

For an on-shell flavor-diagonal quark current, the longitudinal part of the vacuum gluon propagator does not contribute. For $Q=P'-P$, the on-shell Dirac equations give $Q_\mu\bar u(P')\gamma^\mu u(P) =\bar u(P')(\slashed P'-\slashed P)u(P)=0$. The same cancellation holds for antiquark currents and same-flavor quark--antiquark annihilation currents. Consequently, gluon exchange between these conserved currents contributes through the scalar factor $1/Q^2$.
%%%%%%%%%%%%%%%%%%%%%%%%%%%%%%%%%%%%%%%%%%%%%%%%%%%%%%%%%%%%%%%%%%%%%%%%%%%%%%%%%%%%%%%%%%%%%%%%%%%%%%%%%%
\subsection{Quark--quark and quark--antiquark scattering} \label{subsec:quark_scattering_amplitudes}
\begin{figure}[t]
\centering
\includegraphics[width=\linewidth]{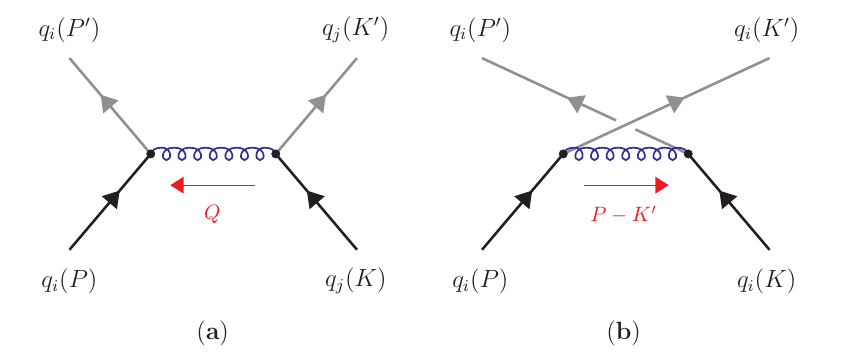}
\caption{Tree-level diagrams for $q_iq_j\to q_iq_j$.  The $t$-channel diagram contributes for all flavors; the $u$-channel diagram must also be included when the two quarks are identical.}
\label{fig:qq_scattering_diagrams}
\end{figure}

\begin{figure}[t]
\centering
\includegraphics[width=\linewidth]{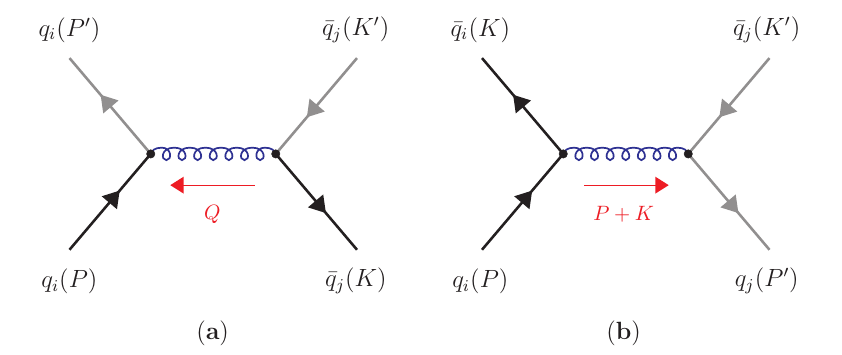}
\caption{Tree-level diagrams for quark--antiquark scattering. (a) $t$-channel exchange for $q_i\bar q_j\to q_i\bar q_j$. (b) $s$-channel exchange for $q_i\bar q_i\to q_j\bar q_j$. The two diagrams interfere in same-flavor elastic scattering,
$q_i\bar q_i\to q_i\bar q_i$.}
\label{fig:qqbar_scattering_diagrams}
\end{figure}

All Born amplitudes below are evaluated with the same real strong coupling $g$. Common overall phases are suppressed below, whereas the relative signs between diagrams that contribute to the same final state are retained.
%The coupling multiplying a diagram in the Mandelstam channel $x\in\{s,t,u\}$ is denoted by $g^2(\mathcal Q_x^2)$; its effective-charge definition and the choice of the positive scale $\mathcal Q_x^2$ are given in Sec.~\ref{sec:numerical_setup}. Common overall phases are suppressed below, whereas the relative signs between diagrams that contribute to the same final state are retained. 
The squared matrix elements displayed below are summed over all final-state spin and color configurations and averaged over the spin and color configurations of the two unpolarized incoming particles, i.e.,
\begin{equation}
\overline{|\mathcal M_{ab\to cd}|^2} =\frac{1}{\nu_a\nu_b} \sum_{\substack{\text{all external}\\ \text{spins and colors}}} |\mathcal M_{ab\to cd}|^2,
\label{eq:matrix_element_average_definition}
\end{equation}
where $\nu_q=\nu_{\bar q}=6,$ and $ \nu_g=16$. The tree-level diagrams for quark--quark and quark--antiquark scattering are shown in Figs.~\ref{fig:qq_scattering_diagrams} and~\ref{fig:qqbar_scattering_diagrams}, respectively. 
%%%%%%%%%%%%%%%%%%%%%%%%%%%%%%%%%%%%%%%%%%%%%%%%%%%%%%%%%%%%%%%%%%%%%%%%%%%%%%%%%%%%%%%%%%%%%%%%%%%%%%%%%%
\paragraph{Single $t$-channel exchange:} 
For the process $q_i(P)+q_j(K)\to q_i(P')+q_j(K')$, the $t$-channel amplitude is
\begin{align}
\mathcal M_t^{qq;ij} ={}& \frac{g^2}{t} \left[\bar u_i(P')\gamma^\mu T^A u_i(P)\right]\notag\\
&\times\left[\bar u_j(K')\gamma_\mu T^A u_j(K)\right].
\label{eq:t_channel_quark_amplitude}
\end{align}
For $q_i(P)+\bar q_j(K)\to q_i(P')+\bar q_j(K')$, one replaces the second fermion current and writes
\begin{align}
\mathcal M_t^{q\bar q;ij} ={}&\frac{g^2}{t} \left[\bar u_i(P')\gamma^\mu T^A u_i(P)\right]\notag\\
&\times\left[\bar v_j(K)\gamma_\mu T^A v_j(K')\right].
\label{eq:t_channel_quark_antiquark_amplitude}
\end{align}
The required spin projectors and generator normalization utilized here are given by: 
$\sum_\lambda u_\lambda(R)\bar u_\lambda(R)=\slashed R+m, \, \sum_\lambda v_\lambda(R)\bar v_\lambda(R)=\slashed R-m, \, \operatorname{Tr}(T^AT^B)= ({1}/{2}) \delta^{AB}.$ Since the squared matrix element is averaged over the two incoming colors and summed over the outgoing colors, we have, ${1}/{N_c^2} \sum_{\alpha,\beta,\gamma,\delta} \left|\sum_A T^A_{\gamma\alpha}T^A_{\delta\beta}\right|^2 =({N_c^2-1})/({4N_c^2}) = {2}/{9}$ for $ N_c=3$. Here $\alpha$ and $\beta$ denote the colors of the two incoming fermions, whereas $\gamma$ and $\delta$ denote the outgoing colors. For example, including the incoming spin average, the two quark traces give $1/4$ $\operatorname{Tr}\!\left[ (\slashed P'+m_i)\gamma^\mu(\slashed P+m_i)\gamma^\nu \right] \operatorname{Tr}\!\left[ (\slashed K'+m_j)\gamma_\mu(\slashed K+m_j)\gamma_\nu \right] = 2\left[ (s-m_i^2-m_j^2)^2 +(m_i^2+m_j^2-u)^2 +2t(m_i^2+m_j^2) \right].$ The antiquark projectors lead to the same polynomial. Hence, for $i\ne j$,
\begin{align}
\overline{|\mathcal M_{ij}^{(t)}|^2} ={}&\frac{4g^4}{9t^2} \left[ (s-m_i^2-m_j^2)^2 +(m_i^2+m_j^2-u)^2\right.\nonumber\\ 
+&\left.2t(m_i^2+m_j^2) \right].
\label{eq:M2_distinct_t}
\end{align}
Equation~\eqref{eq:M2_distinct_t} applies to distinct-flavor $q_iq_j$, $q_i\bar q_j$, and their charge-conjugate channels. It also provides the diagonal $t$-channel contribution to the equal-flavor cases.
%%%%%%%%%%%%%%%%%%%%%%%%%%%%%%%%%%%%%%%%%%%%%%%%%%%%%%%%%%%%%%%%%%%%%%%%%%%%%%%%%%%%%%%%%%%%%%%%%%%%%%%%%%
\paragraph{Identical-quark scattering:}
For $q_iq_i\to q_iq_i$, the exchange of the two identical outgoing quarks gives the scattering amplitude as
\begin{align}
\mathcal M_u^{qq;i} ={}& \frac{g^2}{u} \left[\bar u_i(K')\gamma^\mu T^A u_i(P)\right] \left[\bar u_i(P')\gamma_\mu T^A u_i(K)\right],
\label{eq:u_channel_identical_quark_amplitude}
\end{align}
and Fermi statistics requires the antisymmetrized amplitude $\mathcal M_{q_iq_i}=\mathcal M_t^{qq;ii}-\mathcal M_u^{qq;i}.$ 
The crossed color contraction gives $-(N_c^2-1)/(4N_c^3)=-2/27$. The spin-averaged crossed Dirac trace is $1/4$ $\operatorname{Tr}\!\left[ (\slashed P'+m_i)\gamma^\mu(\slashed P+m_i)\gamma^\nu (\slashed K'+m_i)\gamma_\mu(\slashed K+m_i)\gamma_\nu \right] =2(s-2m_i^2)(6m_i^2-s).$ Combining the two diagonal terms with their interference gives
\begin{align}
\hspace{-.25cm}\overline{|\mathcal M_{q_iq_i}|^2} ={}&\frac{4g^4}{9t^2} \left[(s-2m_i^2)^2 + (2m_i^2-u)^2+4m_i^2t\right] \nn\\
+&\frac{4g^4}{9u^2} \left[(s-2m_i^2)^2+(2m_i^2-t)^2+4m_i^2u\right] \nonumber\\
+&\frac{8g^4}{27 u t} (s-2m_i^2)(6m_i^2-s).
\label{eq:M2_identical_qq}
\end{align}
The same expression holds for $\bar q_i\bar q_i\to\bar q_i\bar q_i$.
%%%%%%%%%%%%%%%%%%%%%%%%%%%%%%%%%%%%%%%%%%%%%%%%%%%%%%%%%%%%%%%%%%%%%%%%%%%%%%%%%%%%%%%%%%%%%%%%%%%%%%%%%%
\paragraph{Quark--antiquark annihilation and flavor conversion:}
For $q_i(P)+\bar q_i(K)\to q_j(P')+\bar q_j(K')$, define the $s$-channel contribution as
\begin{align}
\mathcal M_s^{q\bar q;ij} ={}& \frac{g^2}{s} \left[\bar v_i(K)\gamma^\mu T^A u_i(P)\right]\notag\\
&\times\left[\bar u_j(P')\gamma_\mu T^A v_j(K')\right].
\label{eq:s_channel_qqbar_amplitude}
\end{align}
For $j=i$, the relative phase fixed by the QCD Feynman rules is $\mathcal M_{q_i\bar q_i} =\mathcal M_t^{q\bar q;ii}-\mathcal M_s^{q\bar q;ii}.$ The crossed color factor is again $-2/27$, while the corresponding Dirac trace before the incoming spin average is $\operatorname{Tr}\!\left[ (\slashed K-m_i)\gamma^\alpha(\slashed P+m_i)\gamma^\mu (\slashed P'+m_i)\gamma_\alpha(\slashed K'-m_i)\gamma_\mu \right] =-8(2m_i^2-u)(6m_i^2-u).$
The complete equal-flavor result is
\begin{align}
\hspace{-.2cm}\overline{|\mathcal M_{q_i\bar q_i}|^2} ={}&\frac{4g^4}{9t^2} \left[(s-2m_i^2)^2  + (2m_i^2-u)^2+4m_i^2t\right] \nn\\
+&\frac{4g^4}{9s^2} \left[(2m_i^2-t)^2+(2m_i^2-u)^2+4m_i^2s\right] \nonumber\\
-&\frac{8g^4}{27 t s} (2m_i^2-u)(6m_i^2-u).
\label{eq:M2_same_flavor_qqbar}
\end{align}
For $i\ne j$, the process $q_i\bar q_i\to q_j\bar q_j$ proceeds only through the $s$-channel annihilation diagram. The $s$-channel diagram is allowed because its two vertices contain the separately flavor-diagonal transition $q_i\bar q_i\to g^\ast$ and $g^\ast\to q_j\bar q_j$.
Although the incoming and outgoing masses may differ, each annihilation current is flavor diagonal and conserved. The flavor-conversion result is
\begin{align}
\overline{|\mathcal M_{i\bar i \to j \bar j}|^2} ={}&\frac{4g^4}{9 s^2} \left[ (m_i^2+m_j^2-t)^2 + (m_i^2+m_j^2-u)^2 \right.\nn\\
+& \left.2 s(m_i^2+m_j^2) \right].
\label{eq:M2_flavor_changing_qqbar}
\end{align}
This expression is symmetric under $m_i\leftrightarrow m_j$ and therefore also describes the reverse reaction after relabeling the external momenta. In the massless limit $m_i,m_j\to0$, the four-fermion matrix elements derived above reduce to the standard vacuum-QCD results. Multiplying each incoming-state-averaged expression by $\nu_q^2=36$ yields the fully spin--color-summed normalization used in Appendix~A of Ref.~\cite{Arnold:2003zc}, with which the massless expressions agree.
%%%%%%%%%%%%%%%%%%%%%%%%%%%%%%%%%%%%%%%%%%%%%%%%%%%%%%%%%%%%%%%%%%%%%%%%%%%%%%%%%%%%%%%%%%%%%%%%%%%%%
%%%%%%%%%%%%%%%%%%%%%%%%%%%%%%%%%%%%%%%%%%%%%%%%%%%%%%%%%%%%%%%%%%%%%%%%%%%%%%%%%%%%%%%%%%%%%%%%%%%%%
\subsection{Quark--gluon scattering} \label{subsec:qg_scattering_amplitude}
\begin{figure}[t]
\centering
\includegraphics[width=\linewidth]{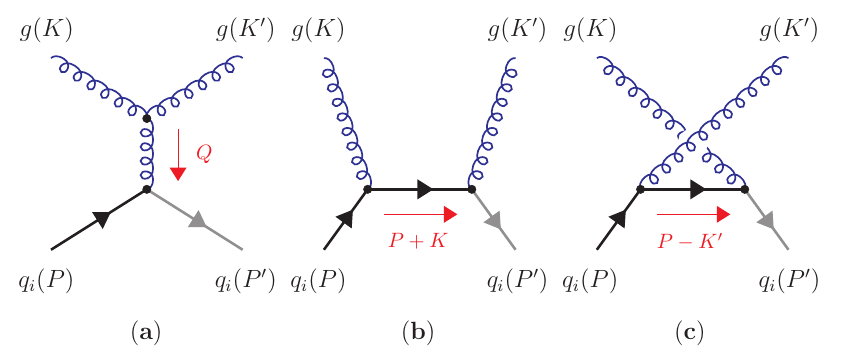}
\caption{Tree-level contributions to $qg\to qg$: (a) $t$-channel gluon exchange, (b) $s$-channel quark exchange, and (c) $u$-channel quark exchange. All diagonal and pairwise interference contributions are retained.}
\label{fig:qg_scattering_diagrams}
\end{figure}

For a quark of flavor $i$, consider the process $q_i(P)+g^A(K,\epsilon) \longrightarrow q_i(P')+g^B(K',\epsilon'),$ with $P^2=P'^2=m_i^2, \, K^2=K'^2=0$, and $Q=P'-P=K-K', \, Q^2=t, \, s+t+u=2m_i^2.$ As shown in Figure~\ref{fig:qg_scattering_diagrams}, the complete tree-level amplitude contains the $s$- and $u$-channel quark-exchange graphs and the $t$-channel gluon-exchange graph; all three pairwise interferences are therefore required.
%\begin{figure}[t]
%\centering
%\begin{minipage}{0.19\linewidth}
%\centering
%\textbf{(a)}\\
%\includegraphics[width=\linewidth]{fig_1_d.pdf}
%\end{minipage}\hfill
%\begin{minipage}{0.31\linewidth}
%\centering
%\textbf{(b)}\\
%\includegraphics[width=\linewidth]{fig_1_b.pdf}
%\end{minipage}\hfill
%\begin{minipage}{0.31\linewidth}
%\centering
%\textbf{(c)}\\
%\includegraphics[width=\linewidth]{fig_1_c.pdf}
%\end{minipage}
%\caption{Tree-level contributions to $qg\to qg$: (a) $t$-channel gluon exchange, (b) $s$-channel quark exchange, and (c) $u$-channel quark exchange. All diagonal and pairwise interference contributions are retained.}
%\label{fig:qg_scattering_diagrams}
%\end{figure}
To fix the momentum and sign convention in the $t$-channel graph, the three-gluon vertex is written with all momenta incoming,
\begin{align}
\hspace{-.2cm} V^{\alpha\beta\gamma}(P,Q,R) ={}&g^{\alpha\beta}(P-Q)^\gamma +g^{\beta\gamma}(Q-R)^\alpha \nn \\
+& \, g^{\gamma\alpha}(R-P)^\beta,
\label{eq:three_gluon_vertex_convention}
\end{align}
where $P+Q+R=0$. Suppressing a common overall phase, the three contributions
are
\begin{subequations}
\label{eq:qg_amplitude_structures}
\begin{align}
\mathcal M_s ={}&g^2\bar u_i(P')\gamma^\nu T^B \frac{\slashed P+\slashed K+m_i}{s-m_i^2} \gamma^\mu T^A u_i(P) \nonumber\\ \times &\epsilon_\mu(K)\epsilon_\nu^*(K'),
\label{eq:qg_s_amplitude}\\
\mathcal M_t ={}&i \frac{g^2}{t} f^{ABC}\, \bar u_i(P')\gamma_\rho T^C u_i(P) \nonumber\\
\times & V^{\rho\mu\nu}(-Q,K,-K') \epsilon_\mu(K)\epsilon_\nu^*(K'),
\label{eq:qg_t_amplitude}\\
\mathcal M_u ={}&g^2 \bar u_i(P')\gamma^\mu T^A \frac{\slashed P-\slashed K'+m_i}{u-m_i^2} \gamma^\nu T^B u_i(P) \nonumber\\ \times& \epsilon_\mu(K)\epsilon_\nu^*(K').
\label{eq:qg_u_amplitude}
\end{align}
\end{subequations}
The color tensors are $c_s=T^BT^A$, $c_u=T^AT^B$, and $c_t=if^{ABC}T^C=[T^A,T^B]$. We define $C_{xy}\equiv {1}/{N_c(N_c^2-1)} \sum_{A,B}\operatorname{Tr}\!\left(c_xc_y^\dagger\right), \,\, x,y\in\{s,t,u\}.$ For $N_c=3$, this gives $C_{ss}=C_{uu}={2}/{9},\, C_{tt}={1}/{2},\, C_{su}=-{1}/{36},\, C_{st}=-{1}/{4},\, C_{ut}={1}/{4},$ where the factor of two in an interference contribution is not included in $C_{xy}$. For the vacuum Born amplitude, the polarization sums in Eq.~\eqref{eq:qg_average_definition} run over the two physical transverse states of each external gluon. 
The effective dressed quark--gluon kernel is defined in Sec.~\ref{subsec:model_scattering_prescription}.
\begin{align}
\overline{|\mathcal M_{q_i g}|^2} &=\frac{1}{4N_c(N_c^2-1)} \notag\\
&\times\sum_{\substack{\text{spins, colors}\\ \text{polarizations}}} |\mathcal M_s+\mathcal M_t+\mathcal M_u|^2,
\label{eq:qg_average_definition}
\end{align}
Using the massive quark--gluon kinematic polynomials~\cite{Sumit:2023oib}, with the quark mass denoted by $m_i$ and the relative signs fixed by the amplitudes and color contractions above, gives
\begin{align}
\overline{|\mathcal M_{q_i g}|^2} ={}&2\frac{g^4}{t^2}(s-m_i^2)(m_i^2-u) +\frac{4g^4}{9(s-m_i^2)^2} \left[(s-m_i^2)\right. \nn \\
\times & (m_i^2-u)  + \left. 2m_i^2(s+m_i^2)\right] +\frac{4g^4}{9(m_i^2-u)^2} \nonumber\\
\times &\left[(s-m_i^2)(m_i^2-u)+2m_i^2(u+m_i^2)\right] \nonumber\\
+&\frac{g^4}{t} \frac{1}{(s-m_i^2)} \left[(s-m_i^2) (m_i^2-u)+m_i^2(s-u)\right] \nonumber \\
-&\frac{g^4}{t} \frac{1}{(m_i^2-u)} \left[(s-m_i^2)(m_i^2-u)-m_i^2(s-u)\right] \nonumber\\
+& \frac{g^4}{9} \frac{m_i^2(4m_i^2-t)}{(s-m_i^2)(m_i^2-u)}.
\label{eq:M2_total_qg}
\end{align}
Equation~\eqref{eq:M2_total_qg} includes all diagonal and pairwise interference contributions to the complete Born result. Individual contributions are not separately gauge invariant; independence from the external-gluon gauge choice applies to the full sum. Charge conjugation implies $\overline{|\mathcal M_{\bar q_i g}|^2}=\overline{|\mathcal M_{q_i g}|^2}$ for the same mass and kinematics. In the massless limit, using $s+t+u=0$, the result reduces to~\cite{Arnold:2003zc}
\begin{align}
\left.\overline{|\mathcal M_{q_i g}|^2}\right|_{m_i=0} ={}&g^4\left[\frac{s^2+u^2}{t^2} -\frac{4}{9} \left(\frac{s}{u}+\frac{u}{s}\right)\right].
\label{eq:M2_qg_massless_check}
\end{align}
The collision functional in Sec.~\ref{sec:formalism} uses the fully spin--color-summed matrix element. For each fixed-species process, the conversion from the incoming-state-averaged expression is made exactly once:
\begin{equation}
\begin{aligned}
|\mathcal M_{ab\to cd}|_{\rm sum}^{2} &=\nu_a\nu_b\, \overline{|\mathcal M_{ab\to cd}|^{2}},\\ 
\nu_a\nu_b &=
\begin{cases}
36, & ab=qq,\ q\bar q,\ \bar q q,\ \bar q\bar q,\\
96, & ab=qg,\ gq,\ \bar qg,\ g\bar q.
\end{cases}
\end{aligned}
\label{eq:summed_from_averaged_amplitude}
\end{equation}
The factors $36$ and $96$ restore only the incoming spin and color sums. Flavor multiplicities arise from the explicit species sum. The symmetry factor $1/8$ in Sec.~\ref{sec:formalism} compensates for the equivalent ordered labelings of the collision functional and is not included again in the squared matrix elements~\cite{Arnold:2003zc}.
%%%%%%%%%%%%%%%%%%%%%%%%%%%%%%%%%%%%%%%%%%%%%%%%%%%%%%%%%%%%%%%%%%%%%%%%%%%%%%%%%%%%%%%%%%%%%%%%%%%%%%%%%%%%%%%%%%%%%%%%%%%%%%
%%%%%%%%%%%%%%%%%%%%%%%%%%%%%%%%%%%%%%%%%%%%%%%%%%%%%%%%%%%%%%%%%%%%%%%%%%%%%%%%%%%%%%%%%%%%%%%%%%%%%%%%%%%%%%%%%%%%%%%%%%%%%%
\section{Nonperturbative Inputs and Numerical Setup} \label{sec:numerical_setup}
We apply the formulation of Secs.~\ref{sec:formalism} and~\ref{sec:matrix_elements} to $(2+1)$-flavor quark--gluon matter
at vanishing chemical potentials. The transport dispersions are $E_f(p,T)=\sqrt{p^2+M_{q_f}^2(T)}, \,\, E_g(p)=p, $ with $M_{q_u}(T)=M_{q_d}(T)\equiv M_l(T)$ and $M_{q_s}(T)\equiv M_s(T)$. The quark masses are the infrared values of the DSE mass functions and treated as momentum-independent at each temperature. In the kinematics and amplitudes of Secs.~\ref{sec:formalism} and~\ref{sec:matrix_elements}, we therefore set $m_i=M_{q_i}(T)$. The external gluons remain massless. The spin--color degeneracies are $\nu_q=\nu_{\bar q}=6$ per flavor and $\nu_g=16$. 

\subsection{DSE computed occupations and statistical weights} \label{subsec:dse_inputs}

%\CFei{Yi, please describe a bit what has been done here with the number density momentum distribution.}
%\CYi{I'm nearly done.}

We reconstruct the quark and gluon occupation functions $F_a(p,T)$, defined per spin and color state, from the in-medium quark and gluon propagators computed from the DSE approach. The isospin and charge-conjugation symmetry give $F_u=F_d=F_{\bar u}=F_{\bar d}\equiv F_l$ and $F_s=F_{\bar s}$. 

For quarks, we follow Ref.~\cite{Lu:2025cls} and use the normalized propagator $\bar G_q(P_E)=Z_q^E(P_E)G_q(P_E)$. Writing $P_E=(\omega_n, p)$, we define $\widetilde\omega_{n,c} =\omega_n+\imag\mu_q+2\pi T \varphi_c, \,\, \omega_n=(2n+1)\pi T,$
where $\mu_q$ is the quark chemical potential and $\varphi_c$ denotes the gluonic background in color component $c$~\cite{Lu:2025cls}. The inverse propagator and dressed energy function are
\begin{subequations}
\begin{align}
G_q^{-1}(P_E) = &Z_q^E(P_E) \bigg[ \imag\gamma_0\widetilde\omega_{n,c} +\imag\bm\gamma\cdot \bm p\, \frac{Z_q^M(P_E)}{Z_q^E(P_E)}  \nn \\
+ &   \, M_q(P_E) \bigg],  \\
\mathcal E_q(\omega_n, p;T) = &\sqrt{ \left(\frac{Z_q^M}{Z_q^E}\right)^2 p^2+M_q^2}, 
\label{eq:dressed-disperion-qrk}
\end{align}
\end{subequations}
where $M_q$ is the quark mass function and the root with $\operatorname{Re}\mathcal E_q>0$ is taken. The net quark number density then reads
\begin{align}
\frac{\langle\hat N_q-\hat N_{\bar q}\rangle}{V} ={}&-\operatorname{Tr}[\gamma_0\bar G_q]  =4T\sum_n\int_{ p}\operatorname{tr}_c \frac{\imag\widetilde\omega_{n,c}} {\widetilde\omega_{n,c}^{\,2}+\mathcal E_q^2} \nonumber\\
={}&2\imag T\sum_n\int_{p} \sum_{\zeta=\pm1}\operatorname{tr}_c \frac{1} {\widetilde\omega_{n,c}-\imag\zeta\mathcal E_q}.
\label{eq:net-qrk-density}
\end{align}
One can then see in Eq.~\eqref{eq:net-qrk-density} that for $\zeta=\pm 1$, the ``positive'' and ``negative'' branch $\pm\mathcal E_q(\omega_n,p;T)$ matches phenomenologically the particle and antiparticle dispersion~\cite{Xin:2014ela}. Therefore, we can naturally identify the quark and antiquark occupation with $\zeta=1$ and $-1$ respectively through summing over the Matsubara frequencies:
\begin{align}
F_{q,\pm}( p,T) =\frac{\pm\imag}{N_c}\sum_n^\prime \operatorname{tr}_c \left[ \widetilde\omega_{n,c}\mp\imag\mathcal E_q \right]^{-1}.
\label{eq:occupation-qrk}
\end{align}
Note that a proper regularization is needed for the Matsubara frequency sum in Eq.~\eqref{eq:occupation-qrk} in order to subtract the vacuum contribution. Here we adopt the Euclidean contour subtraction~\cite{Gao:2015kea,Isserstedt:2019pgx}:
%\begin{align}
%\sum_{n} \!^{\prime} = T \!\! \sum_{\omega_n=-\infty}^{\infty} - \int_{-\infty}^{\infty} \left. \frac{d \omega_n}{2\pi} \right|_{\mu_q=0}. \label{eq:Eucl-reg}
%\end{align} 
\begin{equation}
\sum_n^{\prime} h(\omega_n) \equiv T\sum_{n=-\infty}^{\infty}h(\omega_n) - \left. \int_{-\infty}^{\infty} \frac{d\omega}{2\pi}\,h(\omega) \right|_{\mu_q=0}. \label{eq:Eucl-reg}
\end{equation}
The validity of such reconstruction can be straightforwardly seen if one considers the bare quark propagator $G_q^{-1} \to \imag\gamma_{0}(\omega_n + \imag \mu_{q}) + \imag \spatial{\gamma}\cdot \bm{p} + m_f$, and a vanishing gluonic background. In this limit, the quark and antiquark occupations reduce to the free Fermi--Dirac distributions, $F_{q,\pm}(p,T)\to [\exp((\sqrt{p^2+m_f^2}\mp\mu_q)/T)+1]^{-1}$.
\begin{figure*}[t]
\centering
\begin{minipage}[t]{0.48\textwidth}
  \centering
  \includegraphics[width=\linewidth]{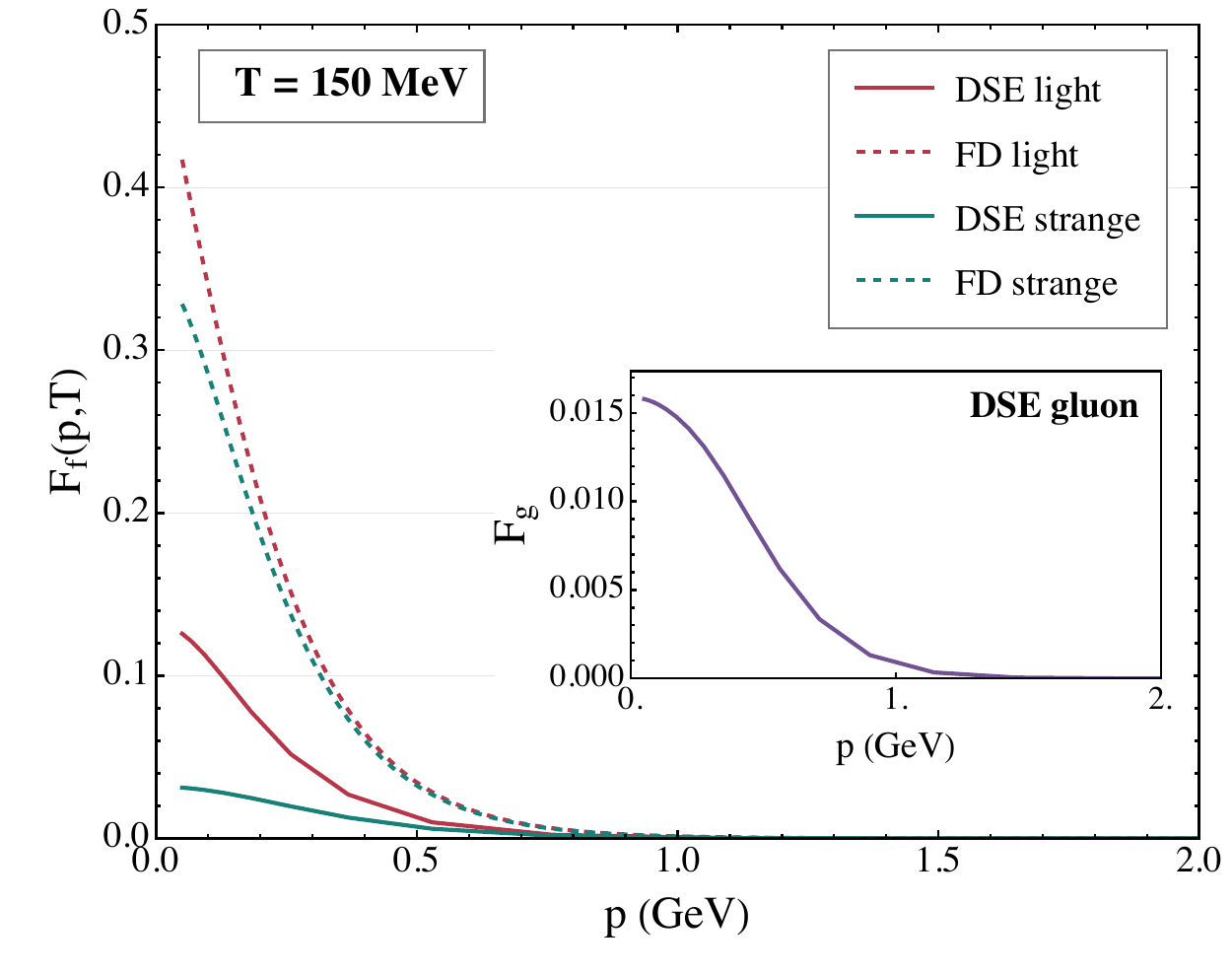}
  \textbf{(a)}\par\smallskip
\end{minipage}\hfill
\begin{minipage}[t]{0.47\textwidth}
  \centering
  \includegraphics[width=\linewidth]{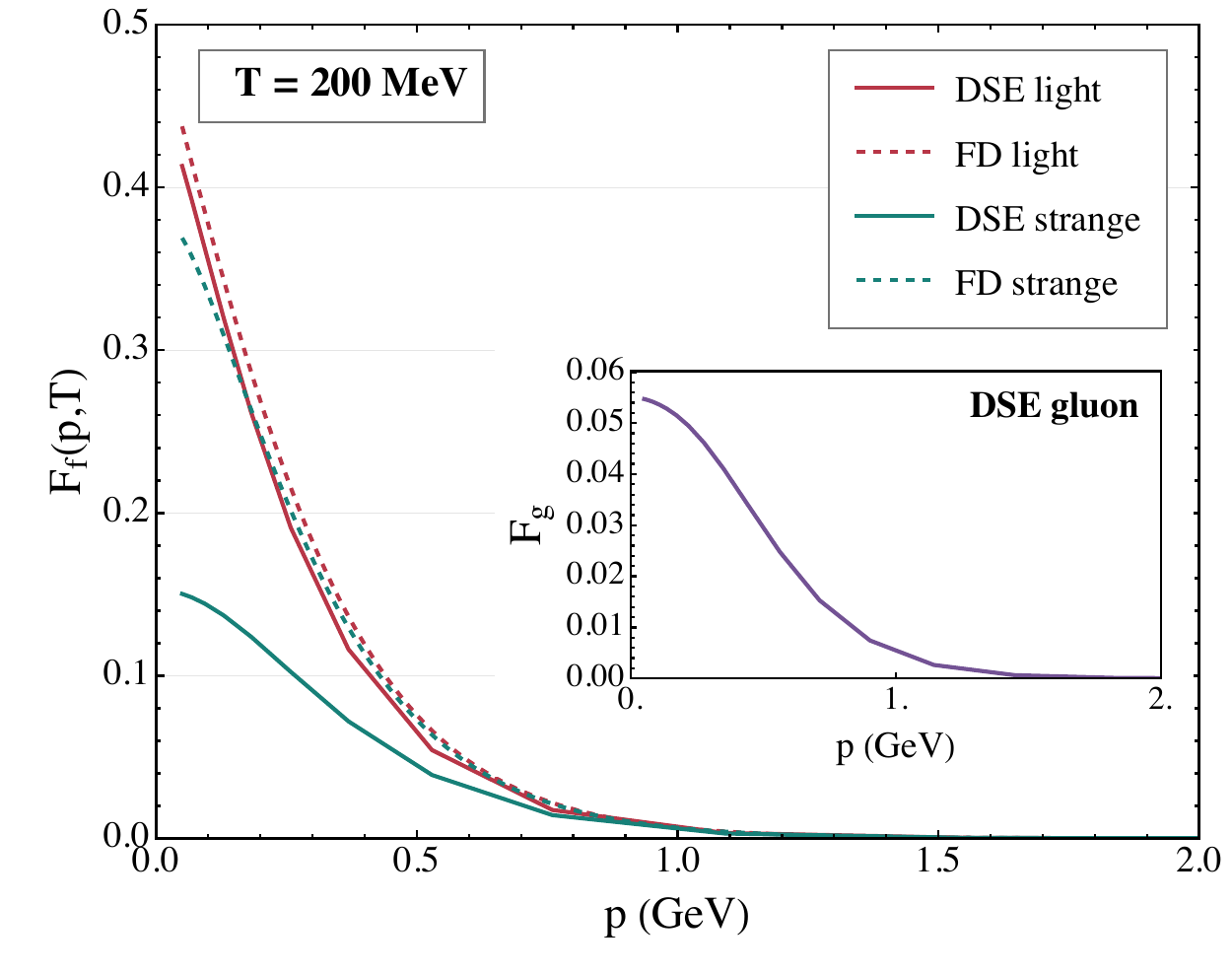}
  \textbf{(b)}\par\smallskip
\end{minipage}
\caption{Quark and gluon occupation functions at vanishing chemical potentials for (a) $T=150~\mathrm{MeV}$ and (b) $T=200~\mathrm{MeV}$. Solid curves show the DSE occupations $F_l(p,T)$ and $F_s(p,T)$; dashed curves show Fermi--Dirac references with fixed masses $m_l^{\rm ref}=5~\mathrm{MeV}$ and $m_s^{\rm ref}=95~\mathrm{MeV}$. Insets show the DSE gluon occupation $F_g(p,T)$, with separate vertical scales in the two panels. All occupations are defined per spin and color state.}
\label{fig:occupation_functions}
\end{figure*}
For gluons, we calculate the gluon propagator at finite temperature and chemical potential as in Ref.~\cite{Lu:2025cls} and then fit the data with the Gribov--Zwanziger parametrization of the scalar Euclidean propagator~\cite{Dudal:2008sp} as:
\begin{equation}
G_A(z,T)= \frac{z+M^2(T)} {z^2+zM^2(T)+\lambda^4(T)},
\end{equation}
where $z=(\omega_n^{(g)})^2+ p^2$, $\omega_n^{(g)}=2n\pi T$, and $M(T)$ and $\lambda(T)$ are temperature-dependent fit parameters. The corresponding dressed energy satisfies
\begin{equation}
\mathcal E_g^2(\omega_n^{(g)}, p;T) = p^2+ M_g^2((\omega_n^{(g)})^2+ p^2;T)
\end{equation}
with $\operatorname{Re}\mathcal E_g>0$ and 
\begin{equation}
M_g^2(z;T)=\frac{\lambda^4(T)} {z+M^2(T)}.
\end{equation}
Using the same subtraction prescription with bosonic Matsubara frequencies, the gluon occupation is
\begin{equation}
F_g( p,T)= \sum_n^\prime \left[ \imag\omega_n^{(g)} +\mathcal E_g(\omega_n^{(g)}, p;T) \right]^{-1}.
\label{eq:occupation-gluon}
\end{equation}
%
%A similar idea applies to the gluon occupation, where the key is to extract the corresponding energy dispersion. Here we apply the Gribov-Zwanziger fit to the in-medium gluon propagator:
%\begin{align}
%G_A(p^2) = \frac{p^2 + M^2}{p^4+p^2 M^2+\lambda^4}, \quad p^2 = \omega_n^2+\spatial{p}^2.
%\end{align}
%The fit parameters then define the energy dispersion:
%\begin{align}
%E_g^2(\omega_n,\spatial{p}) = \spatial{p}^2 + \frac{\lambda^4}{\omega_n^2+\spatial{p}^2+M^2},
%\end{align}
%and the respective gluon occupation reads:
%\begin{align}
%F_g(\spatial{p},T) = \sum_{n}^{\prime} [\imag \omega_n + E_g(\omega_n,\spatial{p})]^{-1}.  \label{eq:occupation-gluon}
%\end{align}
Figure~\ref{fig:occupation_functions} illustrates the occupation functions on either side of the reference crossover temperature $T_c=155~\mathrm{MeV}$. At $T=150~\mathrm{MeV}$, both quark occupations lie substantially below their Fermi--Dirac references. At $T=200~\mathrm{MeV}$, the light-quark occupation is close to its reference, while the strange-quark occupation remains suppressed. The gluon occupation also increases between these two temperatures, as shown in the insets. The dressed propagators and energies determine the occupation functions, whereas the transport kinematics uses the on-shell dispersions specified above. The number and energy densities of species $a$ are
\begin{equation}
\begin{aligned}
n_a(T) &=\frac{\nu_a}{2\pi^2}\int dp\,p^2 F_a(p,T),\\ 
\epsilon_a(T) &=\frac{\nu_a}{2\pi^2}\int dp\,p^2 E_a(p,T)F_a(p,T).
\end{aligned}
\label{eq:diagnostic_moments}
\end{equation}
%Here $I_a(T)$ denotes the momentum integration interval. 
We evaluate the density moments over a finite momentum interval for each species using the occupation functions defined in Eqs.~\eqref{eq:occupation-qrk} and~\eqref{eq:occupation-gluon}. The light and strange sectors include $(u,d,\bar u,\bar d)$ and $(s,\bar s)$, respectively. Their sums define the quark contribution, and adding the gluon contribution gives the total. The mean energy per particle in each sector is the ratio of its summed energy density to its summed number density. Using the standard massless Fermi--Dirac and Bose--Einstein number densities at vanishing chemical potentials~\cite{Kolb:1990vq}, we obtain the Stefan--Boltzmann limits over the full momentum range:
\begin{equation}
\begin{aligned}
\frac{n_L^{\rm SB}}{T^3} &= \frac{18\zeta(3)}{\pi^2}, &\qquad \frac{n_S^{\rm SB}}{T^3} &= \frac{9\zeta(3)}{\pi^2},\\
\frac{n_g^{\rm SB}}{T^3} &= \frac{16\zeta(3)}{\pi^2}, &\qquad \frac{n_{\rm tot}^{\rm SB}}{T^3} &= \frac{43\zeta(3)}{\pi^2}.
\end{aligned}
\label{eq:SB_number_density_limits}
\end{equation}
The massless Fermi--Dirac and classical Boltzmann reference values for the mean energy are
\begin{equation}
\left(\frac{\epsilon}{n}\right)_{\rm FD} =\frac{7\pi^4}{180\zeta(3)}\,T, \qquad \left(\frac{\epsilon}{n}\right)_{\rm Boltzmann}=3T.
\label{eq:ideal_mean_energy_benchmarks}
\end{equation}
The quark and antiquark occupations enter both the electric source and the collision weights. The gluon occupation enters only the collision weights, since $Q_g=0$. For transport, we interpolate linearly in momentum at each tabulated temperature and restrict each external momentum to its tabulated range. We prescribe the statistical weights and fractional-charge source as
\begin{align}
\mathcal W_a^{\rm inp}(p,T) &=F_a(p,T)\bigl[1+\xi_aF_a(p,T)\bigr], \nonumber\\
\mathcal P_{ab\to cd}^{\rm inp} &=F_aF_b\bigl(1+\xi_cF_c\bigr)\bigl(1+\xi_dF_d\bigr), \nonumber\\
\bm S_a^{(Q),{\rm inp}}(\bm p) &=TQ_a\,\frac{p}{E_a(p,T)}\, \mathcal W_a^{\rm inp}(p,T)\widehat{\bm p},
\label{eq:input_weight_prescription}
\end{align}
where $F_r=F_r(p_r,T)$ in the collision weight and $\xi_r$ is defined in Sec.~\ref{sec:formalism}. The physical source is $e\bm S^{(Q),{\rm inp}}$. For the tabulated occupations and adopted transport dispersions used here, the equilibrium derivative and detailed-balance identities of Sec.~\ref{sec:formalism} need not hold. We therefore use Eq.~\eqref{eq:input_weight_prescription} as a model prescription, with the same $\mathcal W_a^{\rm inp}$ in the source and current response. The ordered collision integral includes both directions of each reaction with the same squared matrix element and squared response difference. Using the average statistical weight for both directions therefore leaves the integral unchanged.

Using the light--strange basis of Sec.~\ref{subsec:finite_ls_basis}, 
%and denoting the tabulated momentum interval in sector $A$ by $I_A(T)$, 
Eq.~\eqref{eq:input_weight_prescription} gives
\begin{align}
\widetilde S_{Am}^{(Q)} ={}&\frac{b_A}{2\pi^2T^2} \int dp\,p^2\frac{p}{E_A(p,T)}  F_A(p,T) \nn \\
\times & \, \bigl[1-F_A(p,T)\bigr]\phi^{(m)}(p),
\label{eq:sector_sources_DSE}
\end{align}
where $b_L=4\sqrt5,\, b_S=-4,$ $F_L=F_l$, $F_S=F_s$, $E_L(p,T)=\sqrt{p^2+M_l^2(T)}$ and $E_S(p,T)=\sqrt{p^2+M_s^2(T)}$. The factors $b_A=\sum_a\nu_aQ_a\zeta_a^{(A)}$ include both quarks and antiquarks. In each sector, the source integral extends over the full momentum range available for the occupation function $F_A(p,T)$.

\subsection{Nonperturbative scattering kernel} \label{subsec:model_scattering_prescription}

For internal gluon exchange, we use a Landau-gauge propagator with an infrared scalar parametrization based on the DSE gluon mass function $M_{g}(z,T)$ with the conventional overall factor $-i$ suppressed~\cite{Dudal:2008sp},
\begin{equation}
G_{AB}^{\mu\nu}(Q;T) =\delta_{AB} \left(g^{\mu\nu}-\frac{Q^\mu Q^\nu}{Q^2}\right) G_{\rm ex}(Q^2,T),
\label{eq:gribov_gluon_propagator}
\end{equation}
where
\begin{equation}
G_{\rm ex}(Q^2,T) =\frac{Q^2-M^2(T)} {Q^4-M^2(T)Q^2+\lambda^4(T)}.
\label{eq:gluon_signed_exchange}
\end{equation}
Here $G_{\rm ex}(Q^2,T)$ denotes the scalar factor of the exchanged-gluon propagator and $M(T)$, $\lambda(T)$ are fit parameters introduced in Sec.~\ref{subsec:dse_inputs}. The term proportional to $Q^\mu Q^\nu$ vanishes when contracted with a conserved on-shell fermion current, as discussed in Sec.~\ref{sec:matrix_elements}. Note that the Gribov-Zwanziger parametrization yields complex-conjugate poles. Hence, no singularity appears in the scattering kernel that involves the time-like gluon propagator as in Eq.~\eqref{eq:gluon_signed_exchange}.

Besides, the pinch technique and background-field method allow a renormalization-group-invariant effective charge to be defined from the results of the gluon and ghost propagators from the Dyson-Schwinger equations, in analogy with the Gell-Mann--Low charge in QED~\cite{Binosi:2016nme}. This charge is process-independent and has been determined using the DSE approach~\cite{Binosi:2016nme, Cui:2019dwv}. For the scattering kernel, we adopt the vacuum parametrization of Ding et al.~\cite{Ding:2019qlr}, which remains finite at small momenta and approaches the one-loop QCD running at large momenta:
\begin{align}
\alpha_{\rm PI}(\mathcal Q^2) &=\frac{\pi\gamma_m} {\ln[(m_\alpha^2+\mathcal Q^2)/\Lambda_{\rm QCD}^2]}, 
\label{eq:alpha_PI}
\end{align}
\begin{figure*}[t]
\centering
\begin{minipage}[t]{0.48\textwidth}
  \centering
  \includegraphics[width=\linewidth]{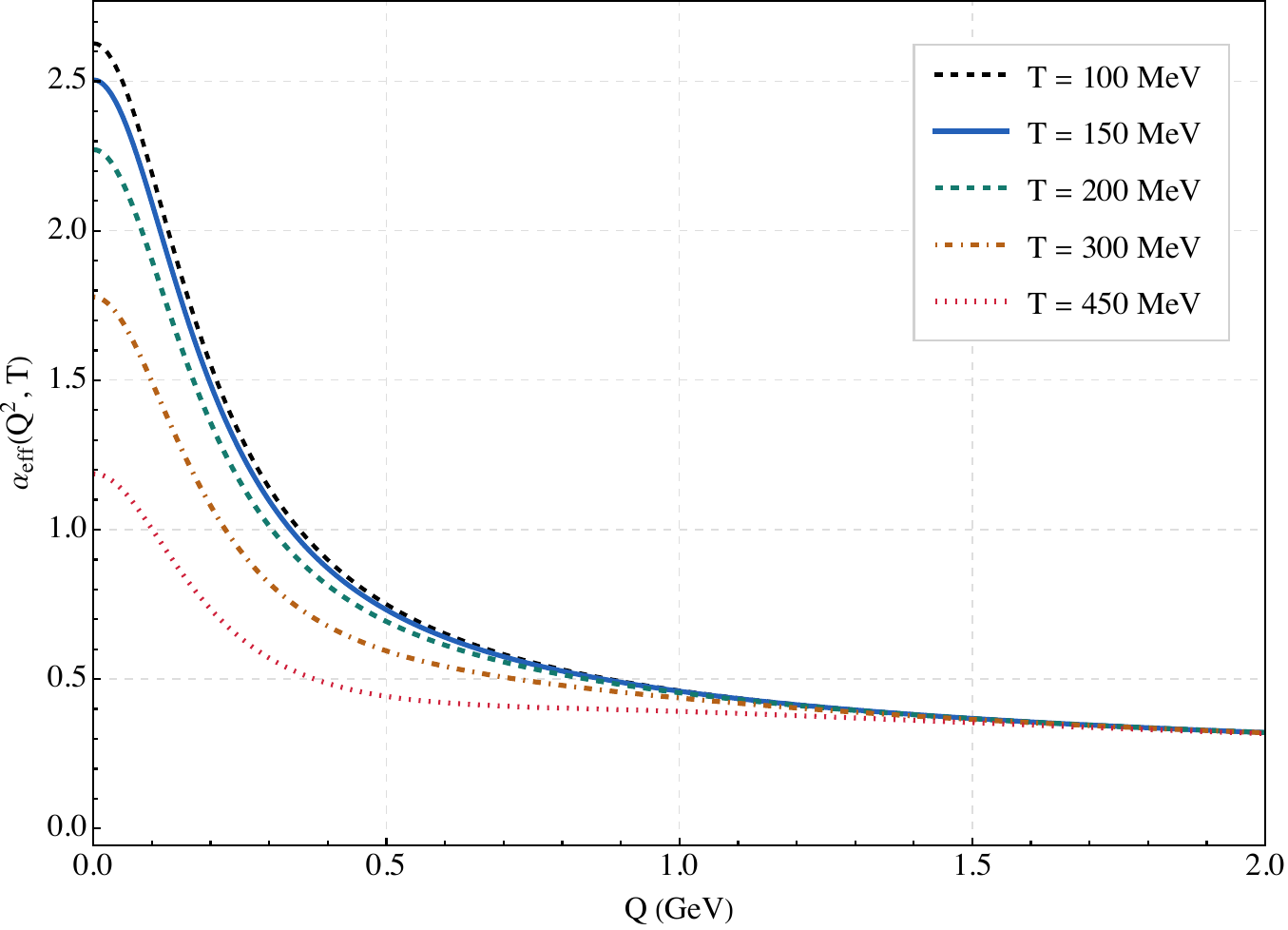}
  \textbf{(a)}\par\smallskip
\end{minipage}\hfill
\begin{minipage}[t]{0.47\textwidth}
  \centering
  \includegraphics[width=\linewidth]{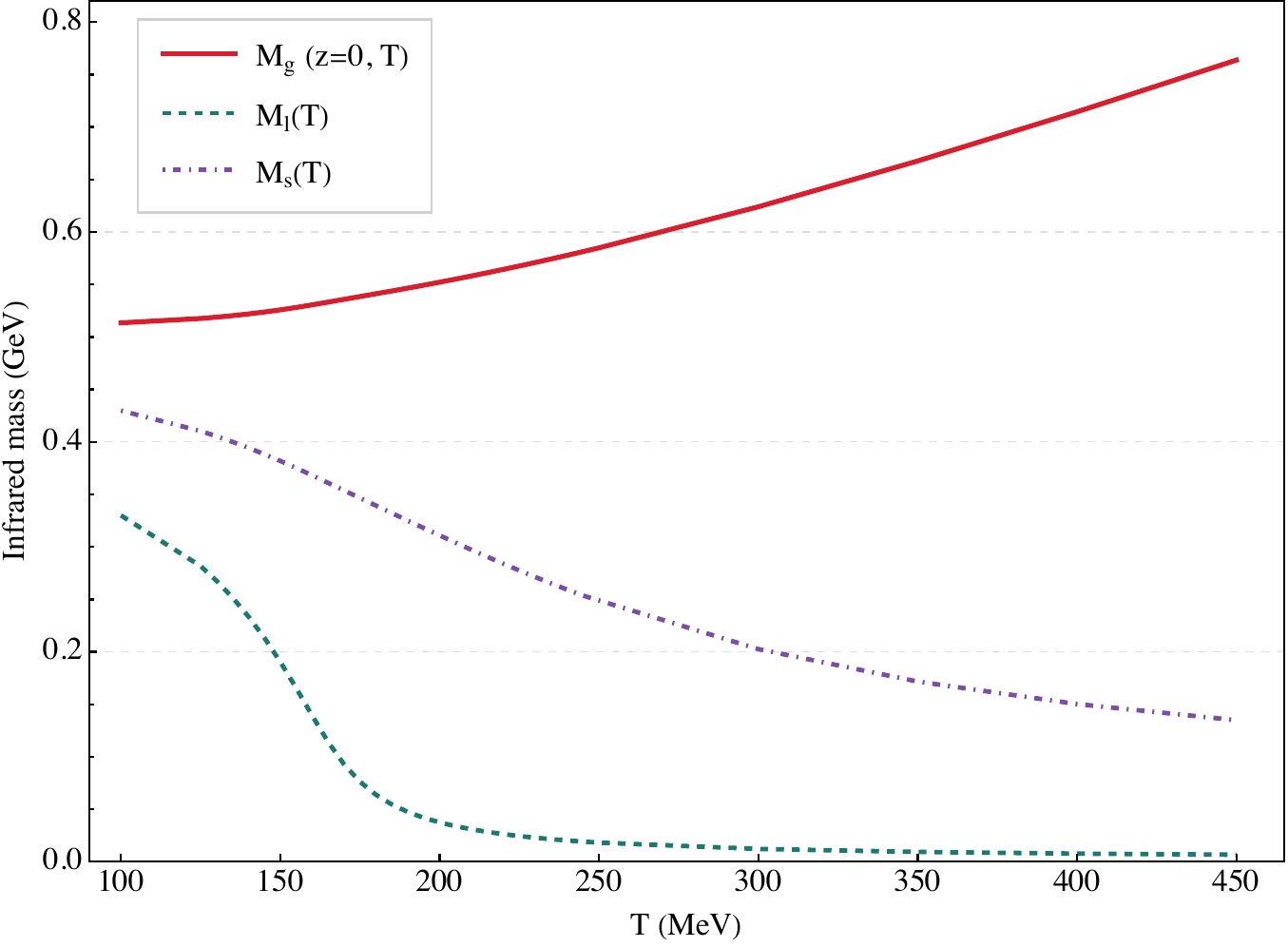}
  \textbf{(b)}\par\smallskip
\end{minipage}
\caption{Nonperturbative inputs to the scattering kernel. (a) Effective coupling $\alpha_{\rm eff}(\mathcal Q^2,T)$ as a function of $\mathcal Q$, with $N_f=3$ and $T_{\rm ref}=100~\mathrm{MeV}$. (b) Infrared gluon mass $M_g(z=0, T)$ and light- and strange-quark masses $M_l(T)$ and $M_s(T)$ as functions of temperature.}
\label{fig:nonperturbative_inputs}
\end{figure*}
We adopt the functional form of Ref.~\cite{Ding:2019qlr} with $m_\alpha=0.30~\mathrm{GeV}$ and set $N_f=3$ in $\gamma_m=12/(33-2N_f)$. We retain $\Lambda_{\rm QCD}=0.23~\mathrm{GeV}$, quoted there for four active flavors, as a model parameter without threshold matching. The temperature dependence is introduced through the ratio of thermal to reference gluon dressings, motivated by the Taylor-coupling construction~\cite{Binosi:2016nme}. We neglect the thermal variation of the ghost dressing~\cite{Gao:2020qsj} and use $T_{\rm ref}=100~\mathrm{MeV}$ as the low-temperature reference. We define
\begin{subequations}
\begin{align}
R_{\rm ref}(z,T) &=\frac{z+M_{g}^2(  z,T_{\rm ref})} {z+M_{g}^2(  z,T)},
\label{eq:thermal_coupling_ratio}\\
\alpha_{\rm eff}(z,T) &=\alpha_{\rm PI}(z)R_{\rm ref}(z,T),
\label{eq:thermal_effective_coupling}\\
g_x^2(T) &=4\pi\alpha_{\rm eff}(\mathcal Q_x^2,T), \qquad x=s,t,u.
\label{eq:channel_coupling_definition}
\end{align}
\end{subequations}
Here $z\geq0$, and $R_{\rm ref}$ uses the full DSE gluon mass function rather than its infrared approximation. We use the same coupling function for all scattering diagrams, with the momentum argument set by the virtuality of the exchanged parton. For the diagrams present in the four-fermion and quark--gluon processes, respectively, we use
\begin{subequations}
\begin{align}
(\mathcal Q_s^2,\mathcal Q_t^2,\mathcal Q_u^2) &=(s,-t,-u), \label{eq:virtualities_four_fermion}\\
(\mathcal Q_s^2,\mathcal Q_t^2,\mathcal Q_u^2) &=(s-M_{q_i}^2(T),-t,M_{q_i}^2(T)-u). \label{eq:virtualities_qg}
\end{align}
\end{subequations}
Here $M_{q_i}(T)$ denotes the infrared quark mass of flavor $i$, obtained by evaluating the DSE quark mass function at $p^2=0$.
%Here, $M_{q_i}(T)$ are the quark mass defined as the quark mass function at $p^2=0$ obtained in DSE. 
These nonnegative arguments fix the coupling scales; the amplitudes retain the signed Mandelstam invariants. Let $\mathcal B_{xx}$ and $\mathcal B_{xy}$ be the diagonal and interference terms of the Born squared amplitudes in Sec.~\ref{sec:matrix_elements}, with $g^4$ omitted. Each $\mathcal B_{xy}$ includes its sign and a factor of two accounting for the interference term contribution. For internal gluon exchange, replacing the Born propagator factor $1/x$ by $G_{\rm ex}(x,T)$ modifies each gluon-exchange amplitude by the dimensionless ratio $d_x(T)=G_{\rm ex}(x,T)/(1/x)=xG_{\rm ex}(x,T)$. Therefore, the squared amplitude becomes
\begin{equation}
\overline{|\mathcal M|^2}_{\rm inp} =\sum_x g_x^4d_x^2\mathcal B_{xx} +\sum_{x<y}g_x^2g_y^2d_xd_y\mathcal B_{xy}.
\label{eq:dressed_squared_amplitude}
\end{equation}
For $qg$ scattering, we apply channel-dependent factors to the individual terms of Eq.~\eqref{eq:M2_total_qg}, using the decomposition of Ref.~\cite{Sumit:2023oib}. We retain the Born vertices and the Born internal-quark propagators with the temperature-dependent quark masses specified above. Only the $t$-channel gluon propagator receives the modification specified by $G_{\rm ex}$, so $d_s=d_u=1$. This defines the effective $qg$ kernel used in the transport calculation. Figure~\ref{fig:nonperturbative_inputs} shows the momentum and temperature dependence of the effective coupling used in the collision kernel in panel (a) and the infrared gluon and quark masses in panel (b).

For the retained channels at vanishing chemical potentials, the light–strange block vanishes in the exact collision integral. We retain the small numerical residuals in the complete $(6\times6)$ solve. Light--strange scattering still contributes to the diagonal blocks, thereby affecting the relaxation of both currents. We evaluate the source integrals by adaptive quadrature, using the tabulated momentum points as subinterval boundaries. In the collision integrals, all four external momenta are restricted to their tabulated supports, with a lower bound of $0.01~\mathrm{GeV}$ on the incoming momenta. These supports, together with the massive kinematic constraints in Sec.~\ref{subsec:phase_space_reduction}, determine the transfer range. We evaluate the five-dimensional collision integrals using Monte Carlo importance sampling, with four independent random seeds and $10^5$ draws per independent matrix entry per seed. Increasing the number of radial basis functions from $N_B=3$ to $N_B=4$ changes $\sigma/T$ by approximately $0.56\%$, $0.09\%$, and $2.89\%$ at $T=150$, $200$, and $450~\mathrm{MeV}$, respectively.
%%%%%%%%%%%%%%%%%%%%%%%%%%%%%%%%%%%%%%%%%%%%%%%%%%%%%%%%%%%%%%%%%%%%%%%%%%%%%%%%%%%%%%%%%%%%%%%%%%%%%%%%%%%%%%%%%%%%%%%%%%%%%%%%%%%%%%%%%%%%%%%%%%%%%%%%%%%%%%%%%%%%%%%%%%%%%%%%%%%%%%%%%%%%%%%%%%%%%%%%%%%%%%%%%%%%%%%%%%%%%%%%%%%%%%%%%%%%%%%%%%%%%%%%%%%%%%%%%%%%%%%%%%%%
\section{Results and Discussion} \label{sec:results}
%%%
We first use the number densities and mean energies per particle to characterize the quark and gluon occupations that enter the transport calculation. We then discuss the temperature dependence of the total electrical conductivity and its light- and strange-quark contributions, and compare the total conductivity with lattice QCD estimates.
%%%%
\subsection{Thermodynamic diagnostics} \label{subsec:results_thermodynamics}
\begin{figure*}[t]
\centering
\begin{minipage}[t]{0.48\textwidth}
  \centering
  \includegraphics[width=\linewidth]{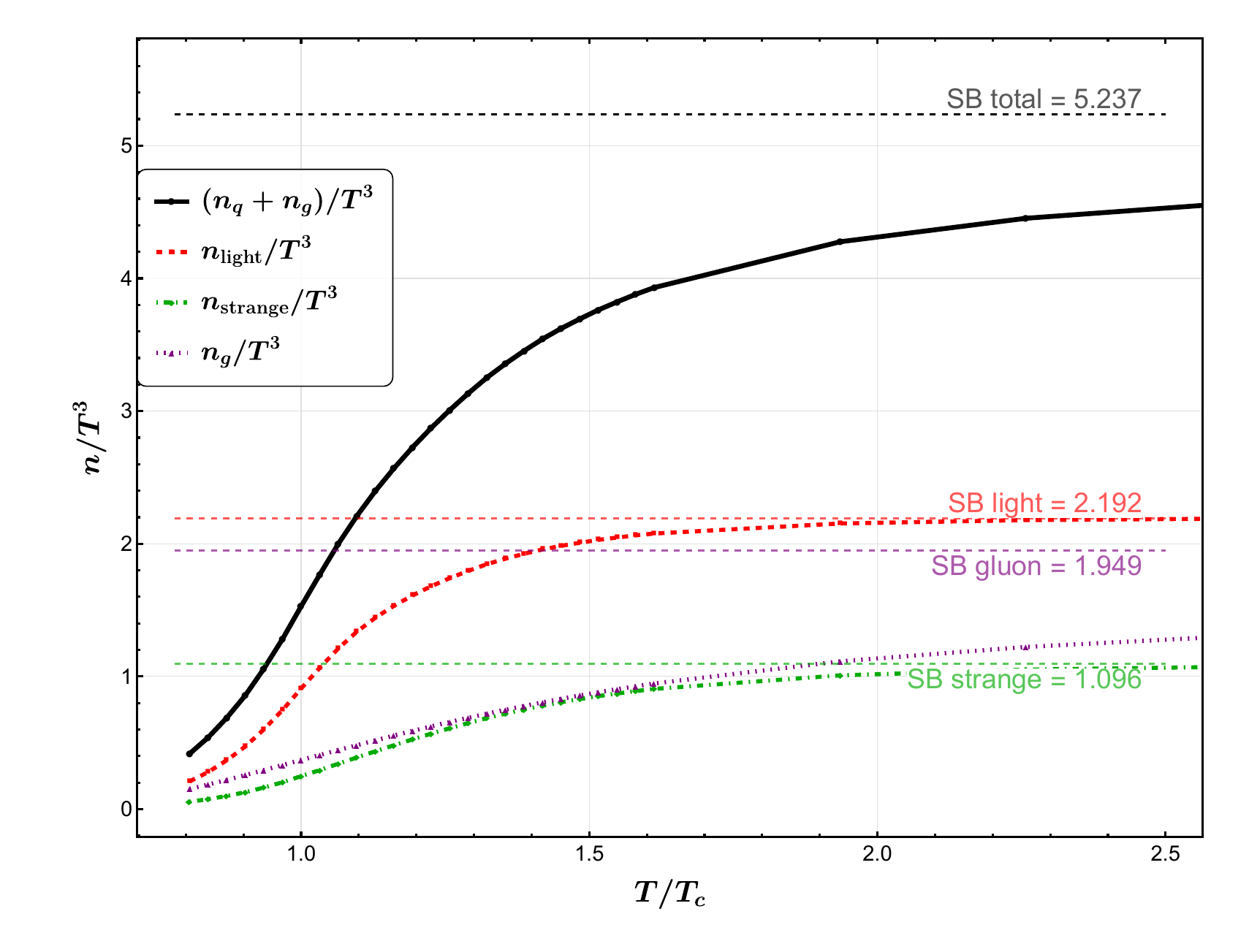}
  \textbf{(a)}\par\smallskip
\end{minipage}\hfill
\begin{minipage}[t]{0.47\textwidth}
  \centering
  \includegraphics[width=\linewidth]{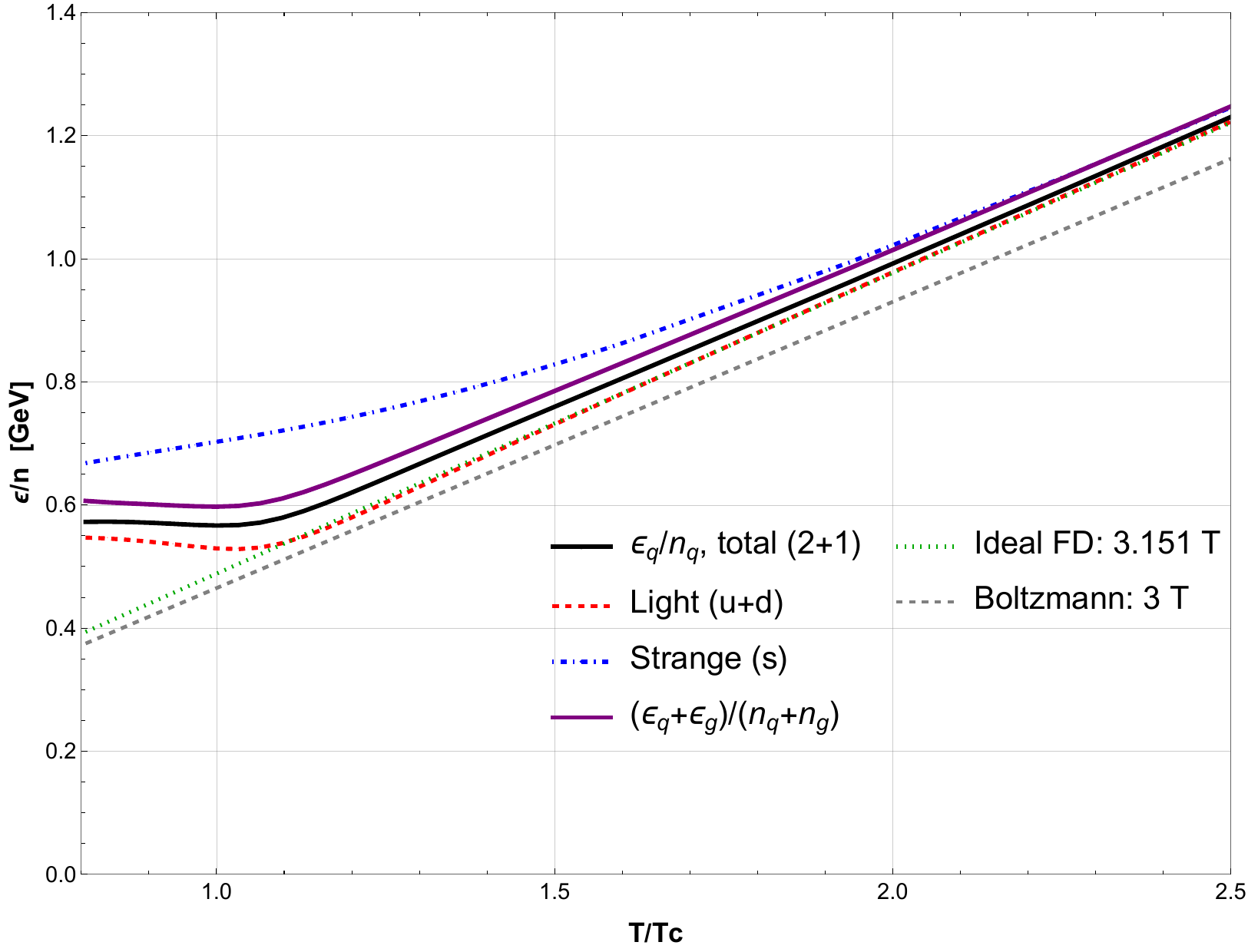}
  \textbf{(b)}\par\smallskip
\end{minipage}
\caption{Thermodynamic moments of the DSE-calculated occupations as functions of $T/T_c$, with $T_c=155~\mathrm{MeV}$. (a) Light, strange, gluon, and total number densities scaled by $T^3$. The quark densities include antiquarks. The horizontal lines are the massless Stefan--Boltzmann limits of Eq.~\eqref{eq:SB_number_density_limits}. (b) Mean energies per particle in the light, strange, combined quark, and full quark--gluon sectors. The Fermi--Dirac and Boltzmann curves are the massless references of Eq.~\eqref{eq:ideal_mean_energy_benchmarks}.}
\label{fig:thermodynamic_diagnostics}
\end{figure*}

In Fig.~\ref{fig:thermodynamic_diagnostics}(a) we plot the scaled number densities $n/T^3$, and in Figure~\ref{fig:thermodynamic_diagnostics}(b) the mean energy per particle $\epsilon/n$ is plotted, which has been obtained from Eq.~\eqref{eq:diagnostic_moments}. The massless ideal-gas benchmarks provide the reference values for both observables.
The total scaled density rises rapidly around the crossover and more slowly at higher temperatures. It increases from $n_{\rm tot}/T^3\simeq1.53$ at $T=T_c$ to $4.45$ at $T/T_c\simeq2.26$, compared with the massless limit of $5.24$. The light sector gives the largest individual contribution throughout the plotted interval, while $n_S/n_L$ increases from about $0.27$ to $0.48$ between these two temperatures. Near the upper end of the plot, the light and strange densities approach their respective Stefan--Boltzmann values from below. The density of gluons accounts for most of the remaining difference in the total. This comparison includes the effect of the finite momentum ranges, since the ideal references integrate over all momenta.

The light, combined-quark, and full quark--gluon mean energies exhibit shallow minima near the crossover and increase at higher temperatures, whereas the strange mean increases throughout the plotted range. The strange mean exceeds the light mean, with the two curves drawing closer at higher temperatures. The combined quark mean lies between them because it weights each sector by its number density. For the adopted momentum ranges, the gluon mean is higher than the combined quark mean at the plotted temperatures, so including gluons raises the full quark--gluon ratio. At $T/T_c\simeq2.26$, the combined quark mean is $\epsilon_q/n_q\simeq3.18T$, close to the massless Fermi--Dirac reference $3.151T$.  

\subsection{Electrical conductivity} \label{subsec:results_conductivity}
\begin{figure*}[t]
\centering
\begin{minipage}[t]{0.48\textwidth}
\centering
\includegraphics[width=\linewidth]{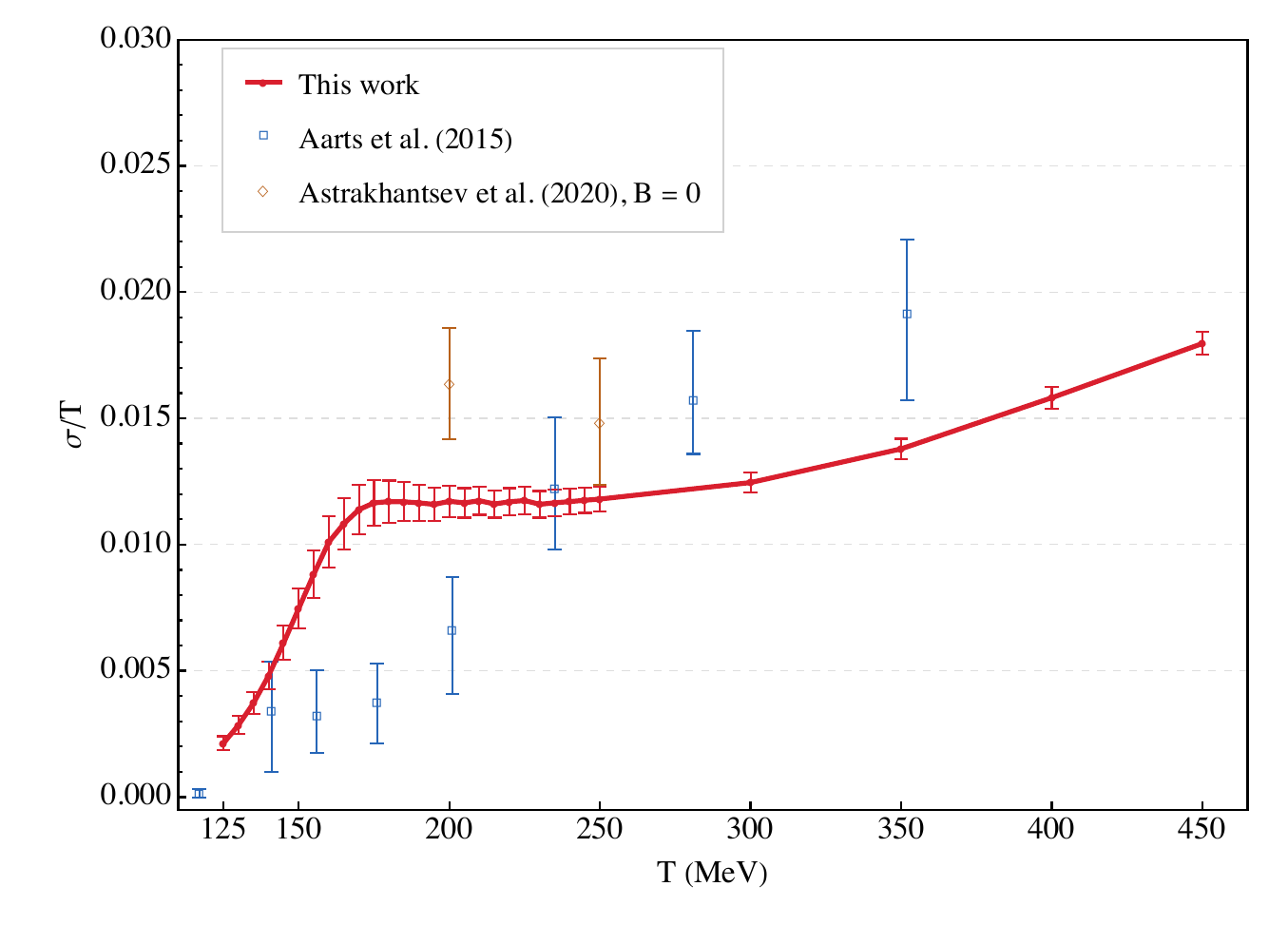}
\textbf{(a)}\par\smallskip
\end{minipage}\hfill
\begin{minipage}[t]{0.48\textwidth}
\centering
\includegraphics[width=\linewidth]{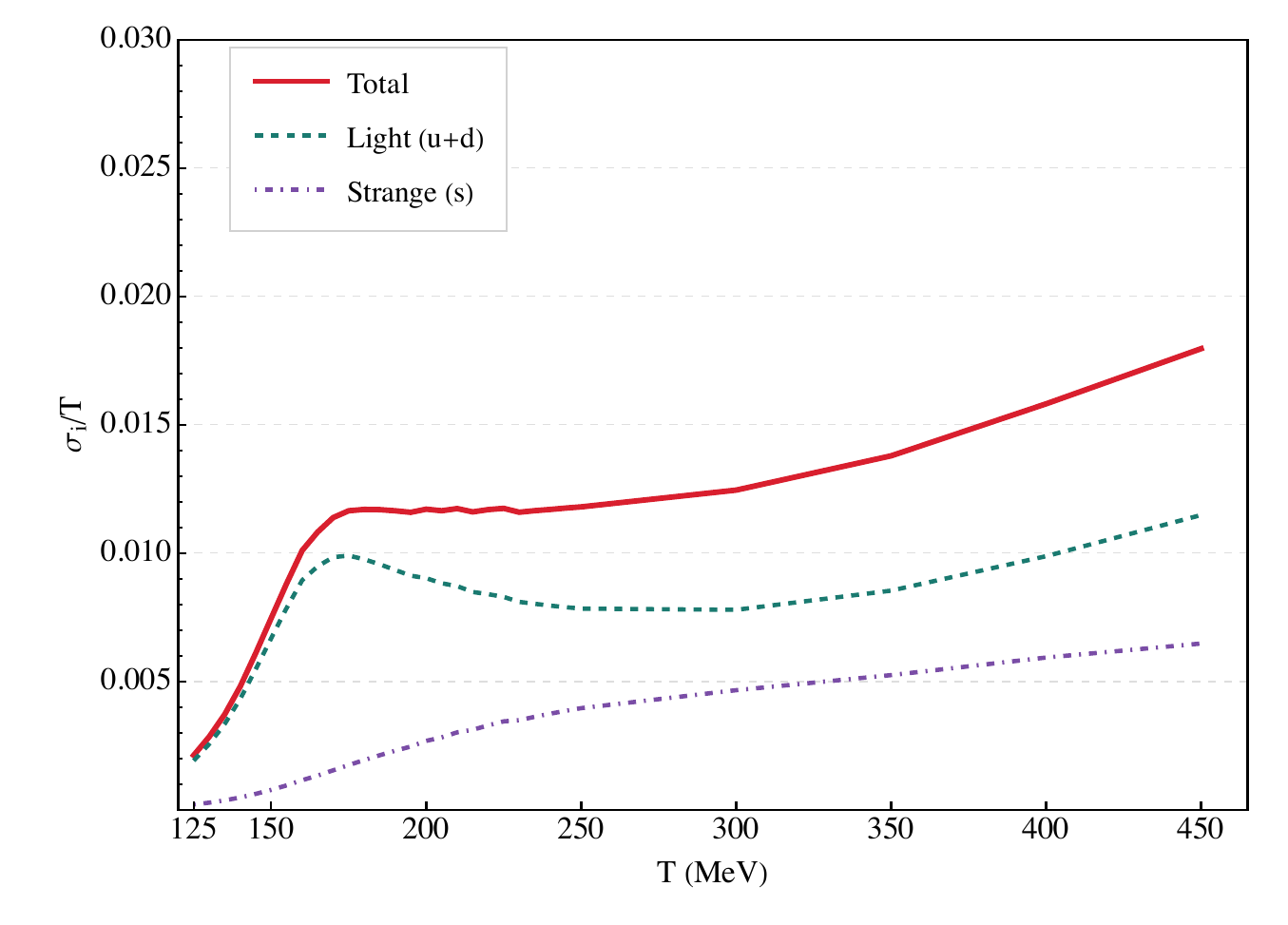}
\textbf{(b)}\par\smallskip
\end{minipage}
\caption{Scaled electrical conductivity $\sigma/T$ as a function of temperature. (a) Total $(2+1)$-flavor conductivity compared with the lattice-QCD estimates of Aarts et al.~\cite{Aarts:2014nba} and Astrakhantsev et al.~\cite{Astrakhantsev:2019zkr} ($B=0$), converted from $\sigma/(C_{\rm EM}T)$ using $C_{\rm EM}=2e^2/3$. Error bars on our results denote Monte Carlo sampling uncertainties. (b) Total conductivity and its light $(u+d)$ and strange $(s)$ contributions, each including the corresponding antiquarks.}
\label{fig:conductivity_total_and_flavor}
\end{figure*}

Fig.~\ref{fig:conductivity_total_and_flavor}(a) shows the temperature dependence of the scaled electrical conductivity $\sigma/T$ over $T=125$--$450~\mathrm{MeV}$. We employ $N_B=3$ radial basis functions in each of the light and strange sectors, resulting in a $6\times6$ collision matrix. The central values are obtained by solving the variational equations with the mean collision matrix. The error bars represent the larger of the standard error estimated from the independent Monte Carlo runs and the linearized standard error propagated from the covariance of the mean collision matrix. These bars describe the observed sampling variation.

The scaled conductivity $\sigma/T$ increases rapidly from $2.13\times10^{-3}$ at $125~\mathrm{MeV}$ to approximately $1.17\times10^{-2}$ at $175~\mathrm{MeV}$. This rapid increase is followed by a broad plateau over $T\simeq175$--$250~\mathrm{MeV}$, within which the variations in $\sigma/T$ are smaller than the estimated numerical uncertainties. At higher temperatures, $\sigma/T$ increases again, reaching $1.80\times10^{-2}$ at $450~\mathrm{MeV}$. However, dimensionful conductivity $\sigma$ increases monotonically in its central values throughout the studied temperature range. The rise of $\sigma/T$ above the plateau is qualitatively consistent with the upward trend inferred from weak-coupling calculations of quark diffusion with a running coupling, both at full leading order and at almost next-to-leading order~\cite{Arnold:2003zc,Ghiglieri:2018dib}.

The origin of the plateau becomes apparent from the individual flavor contributions shown in Fig.~\ref{fig:conductivity_total_and_flavor}(b). The light sector accounts for most of the increase in $\sigma/T$ between $125$ and $175~\mathrm{MeV}$. This rise accompanies the rapid evolution of the light-quark occupations near the chiral crossover (see Fig.~\ref{fig:occupation_functions}). The light-quark contribution develops a local maximum near $175~\mathrm{MeV}$ and subsequently decreases toward a broad minimum around $250$--$300~\mathrm{MeV}$. In contrast, the strange-quark contribution increases over the temperature range studied. Between $175$ and $250~\mathrm{MeV}$, $\sigma_L/T$ decreases from $9.90\times10^{-3}$ to $7.84\times10^{-3}$, while $\sigma_S/T$ increases from $1.75\times10^{-3}$ to $3.96\times10^{-3}$. The near compensation between these two contributions leaves the total $\sigma/T$ approximately constant. From $250$ to $300~\mathrm{MeV}$, the increase in the central value of $\sigma/T$ comes from the strange sector, while $\sigma_L/T$ changes little. Above $300~\mathrm{MeV}$, both contributions increase.

The strange-quark fraction of electrical conductivity, $\sigma_S/\sigma$, increases from approximately $10\%$ at $125~\mathrm{MeV}$ to $34\%$ at $250~\mathrm{MeV}$ and reaches approximately $38\%$ at $350~\mathrm{MeV}$. 
%At higher temperatures, it decreases slightly as the light contribution grows more rapidly. 
The combined light-quark contribution remains dominant throughout the temperature range studied. The growing importance of the strange sector is accompanied by an increase in the relative abundance of strange quarks. As inferred from Figure~\ref{fig:thermodynamic_diagnostics}(a), $n_S/n_L$ increases from approximately $0.27$ at $T_c$ to $0.48$ at $350~\mathrm{MeV}$, approaching the massless ideal-gas limit of $1/2$. However, the relative contributions to electrical conductivity depend also on the electric charges, the quark velocities, and the relaxation of the respective currents.

Comparison with the lattice-QCD estimates in Fig.~\ref{fig:conductivity_total_and_flavor}(a) shows that our results are of the same order of magnitude, although their temperature dependence differs. In particular, the rapid increase in $\sigma/T$ occurs at lower temperatures in our calculation than in the results of Aarts et al.~\cite{Aarts:2014nba}. Our central curve lies above their displayed uncertainty ranges at $156$, $176$, and $201~\mathrm{MeV}$, falls within the range at $235~\mathrm{MeV}$, and lies below their estimates at $281$ and $352~\mathrm{MeV}$. The zero-field results of Astrakhantsev et al.~\cite{Astrakhantsev:2019zkr} are higher than our central values at both $200$ and $250~\mathrm{MeV}$. These comparisons are made at the same absolute temperatures. The lattice ensembles of Aarts et al. have a pion mass of $M_\pi=384(4)~\mathrm{MeV}$ and a Polyakov-loop crossover temperature of $185(4)~\mathrm{MeV}$~\cite{Aarts:2014nba}, while Astrakhantsev et al. employ physical quark masses~\cite{Astrakhantsev:2019zkr}. Consequently, the same absolute temperature need not correspond to the same stage of the chiral crossover. These differences, together with the uncertainties associated with the reconstruction of the low-frequency spectral function, limit a quantitative comparison. Nevertheless, we note that the rapid increase of the electric conductivity accompanies the rapid change of the light quark occupation function near the chiral phase transition. For higher temperatures above $T\sim 250$ MeV, it quickly converges to the perturbative running behavior.
%%%%%%%%%%%%%%%%%%%%%%%%%%%%%%%%%%%%%%%%%%%%%%%%%%%%%%%%%%%%%%%%%%%%%%%%%%%%%%%%%%%%%%%%%%%%%%%%%%%%%%%%%%%%%%%%%%%%%%%%%%%%%%%%%%%%%%
%%%%%%%%%%%%%%%%%%%%%%%%%%%%%%%%%%%%%%%%%%%%%%%%%%%%%%%%%%%%%%%%%%%%%%%%%%%%%%%%%%%%%%%%%%%%%%%%%%%%%%%%%%%%%%%%%%%%%%%%%%%%%%%%%%%%%%
\section{Summary and Conclusions} \label{sec:summary}
We have calculated the electrical conductivity of $(2+1)$-flavor quark--gluon matter at vanishing chemical potentials using a variational formulation of kinetic theory with a $2\leftrightarrow2$ collision kernel. Nonperturbative medium effects are incorporated through quark and gluon occupation functions reconstructed from the corresponding in-medium DSE propagators. The scattering kernel further combines the quark and gluon propagators matched to the infrared behavior of the DSE quark and gluon mass functions together with an infrared-finite, temperature- and momentum-dependent effective coupling. In this way, we retain the temperature-dependent quark masses and the exact massive kinematics of the included scattering processes. In all, the Boltzmann equation has been upgraded to include the nonperturbative partonic dynamics based on the results of the Dyson-Schwinger equations.

The scaled light- and strange-quark number densities approach their respective Stefan--Boltzmann limits as temperature increases. The relative abundance of strange quarks, characterized by $n_S/n_L$, increases from approximately $0.27$ at $T_c$ to $0.48$ at $350~\mathrm{MeV}$, approaching the massless ideal-gas limit of $1/2$. Over the momentum intervals considered, the gluon sector accounts for most of the remaining deviation of the total scaled number density from its Stefan--Boltzmann limit.

The scaled electrical conductivity $\sigma/T$ rises rapidly from $2.13\times10^{-3}$ at $125~\mathrm{MeV}$ to approximately $1.17\times10^{-2}$ at $175~\mathrm{MeV}$, develops a broad plateau over $T\simeq175$--$250~\mathrm{MeV}$, and subsequently increases to $1.80\times10^{-2}$ at $450~\mathrm{MeV}$. Note that the overall behavior of the electric conductivity is determined by the quark occupation function. The rapid rise arises from changes in the light-quark occupation number around the chiral phase transition. Whether it is massive or massless in the scattering kernel does not alter this behavior. For high temperatures above $T\approx 250$ MeV, the quark occupation number is close to its free limit, which then immediately leads to the perturbative running behavior of the electric conductivity. The flavor decomposition reveals that the plateau arises from the near compensation between the decreasing light-quark and increasing strange-quark contributions. At higher temperatures, both sectors contribute to the renewed rise of $\sigma/T$. The strange-quark fraction of the total conductivity increases from approximately $10\%$ at $125~\mathrm{MeV}$ to $34\%$ at $250~\mathrm{MeV}$ and reaches about $38\%$ at $350~\mathrm{MeV}$. The combined light-quark contribution remains dominant throughout the temperature range studied. 

%With a common electromagnetic normalization, our results are of the same order of magnitude as the available lattice-QCD estimates, although differences remain in their temperature dependence. Around $200~\mathrm{MeV}$, our result lies between the central estimates of Aarts et al.~\cite{Aarts:2014nba} and Astrakhantsev et al.~\cite{Astrakhantsev:2019zkr}. Differences in the lattice setups and uncertainties associated with the spectral reconstruction limit a quantitative comparison. The reported numerical uncertainties account for Monte Carlo sampling. Below the reference crossover temperature $T_c=155~\mathrm{MeV}$, our results continue the partonic description without hadronic charge transport.
Within the DQPM, it has been found that gluon radiation and absorption through $2\leftrightarrow3$ processes moderately reduce the electrical conductivity relative to the $2\leftrightarrow2$ baseline in the thermal regime studied~\cite{Ingrosso:2026oah}. However, we note that for the temperature range considered here, the gluon occupation function is strongly suppressed due to the gluon propagator's effective mass scale. This, in turn, strongly suppresses the contribution of the processes involving external gluons. For $1\leftrightarrow2$ and $2\leftrightarrow3$ processes, there is at least one external gluon; hence, these processes can be safely neglected in this nonperturbative scheme over the currently considered temperature range. An extension of our variational calculation to include effective collinear $1\leftrightarrow2$ processes will help to clarify this situation. We also plan to use the same medium inputs to calculate the shear viscosity $\eta$ and baryon diffusion coefficient $D_B$, with the collision channels appropriate to each coefficient. Computing $\eta$ and $\sigma$ within a common framework would allow us to compare momentum and electric charge transport through $\eta/\sigma$. Extending the calculation to nonzero baryon chemical potential $\mu_B$ would allow us to study how these transport coefficients vary with baryon density.\\
%%%%%%%%%%%%%%%%%%%%%%%%%%%%%%%%%%%%%%%%%%%%%%%%%%%%%%%%%%%%%%%%%%%%%%%%%%%%%%%%%%%%%%%%%%%%%%%%%%%%%%%%%%%%%%%%%%%%%%%%%%%%%%%%%%%%%
%%%%%%%%%%%%%%%%%%%%%%%%%%%%%%%%%%%%%%%%%%%%%%%%%%%%%%%%%%%%%%%%%%%%%%%%%%%%%%%%%%%%%%%%%%%%%%%%%%%%%%%%%%%%%%%%%%%%%%%%%%%%%%%%%%%%%
\begin{acknowledgements}
We would like to thank Guy D. Moore for helpful correspondence. Sumit acknowledges support from the Beijing Natural Science Foundation under Grant No. IS26016, and FG acknowledges support from the National Natural Science Foundation of China under Grant No. W2641003. 
\end{acknowledgements}
%%%%%%%%%%%%%%%%%%%%%%%%%%%%%%%%%%%%%%%%%%%%%%%%%%%%%%%%%%%%%%%%%%%%%%%%%%%%%%%%%%%%%%%%%%%%%%%%%%%%%%%%%%%%%%%%%%%%%%%%%%%%%%%%%%%%%%%
%%%%%%%%%%%%%%%%%%%%%%%%%%%%%%%%%%%%%%%%%%%%%%%%%%%%%%%%%%%%%%%%%%%%%%%%%%%%%%%%%%%%%%%%%%%%%%%%%%%%%%%%%%%%%%%%%%%%%%%%%%%%%%%%%%%%%%%
\bibliography{EC}  

\end{document}